\documentclass[10pt,twocolumn,letterpaper]{article}
\usepackage[pagenumbers]{cvpr}

\usepackage[T1]{fontenc}
\usepackage{graphicx}           
\usepackage{amsmath}            
\usepackage{amssymb}            
\usepackage{booktabs}           
\usepackage{multirow}           
\usepackage{makecell}           
\usepackage{xspace}             
\usepackage{xcolor}             
\usepackage{bm}                 
\usepackage{bibunits}           

\newcommand{\ours}{Noema\xspace}

\newcommand{\xreg}{Compl\xspace}
\newcommand{\xregimg}{Compl+Img\xspace}

\newcommand{\laion}{LAION-fMRI\xspace}
\newcommand{\nsd}{NSD\xspace}

\newcommand{\rsq}{$R^2$\xspace}

\newcommand{\sdv}[1]{\textsubscript{\textcolor{black!60}{$\pm$#1}}}

\definecolor{MyDarkBlue}{rgb}{0,0.08,0.8}

\definecolor{cvprblue}{rgb}{0.21,0.49,0.74}
\usepackage[breaklinks,colorlinks,allcolors=cvprblue]{hyperref}
\hypersetup{
  pdftitle={Noema: Toward a Digital Visual Brain with One Promptable Model},
  pdfsubject={Visual encoding, decoding, and regional completion with one promptable model}
}
\input{inc/inc_buildpart}
\ifdefined\pdfsuppressptexinfo \pdfsuppressptexinfo=-1 \fi

\title{\ours: Toward a Digital Visual Brain with One Promptable Model}
\author{%
{\normalsize Yanchen Wang\textsuperscript{1}, Yunlong Xu\textsuperscript{2},
Josh Wilson\textsuperscript{1}, Ruohan Zhang\textsuperscript{3},
Joy Hsu\textsuperscript{1}, Ehsan Adeli\textsuperscript{1}}\\[4pt]
{\small \textsuperscript{1}Stanford University\quad
\textsuperscript{2}University of Chicago\quad
\textsuperscript{3}Northwestern University}
}
\hypersetup{pdfauthor={Yanchen Wang; Yunlong Xu; Josh Wilson; Ruohan Zhang; Joy Hsu; Ehsan Adeli}}

\begin{document}
\StartMainPaper
\twocolumn[{%
\renewcommand\twocolumn[1][]{#1}%
\maketitle
\begingroup
\centering
\captionsetup{type=figure}
\includegraphics[width=\textwidth]{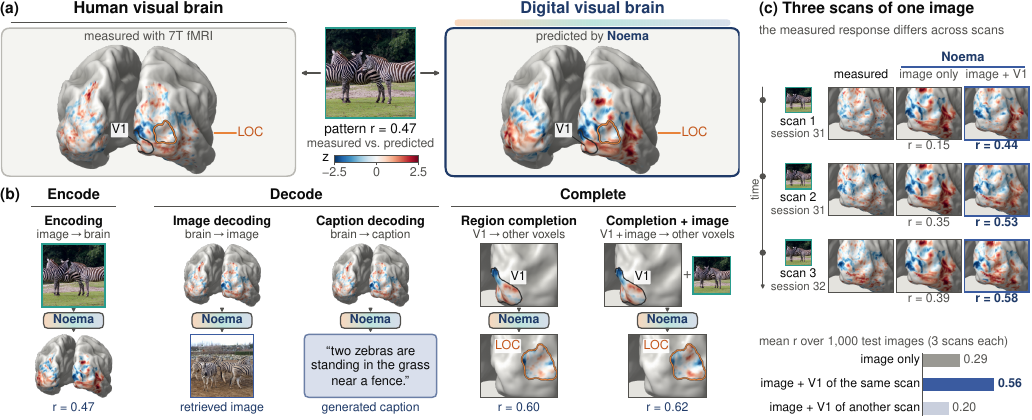}
\caption{\textbf{Encoding, decoding, and completion via a single model.}
(a) Measured fMRI response to a test image and the response that \ours predicts from the image.
(b) Queries as encoding, image retrieval and captioning from fMRI, and completion of unobserved voxels from measured V1, with or without the image.
(c) Responses to one image differ across three viewings (scans). Adding V1 of the same scan to the image improves the prediction, but V1 of another scan does not.
Maps are z-scored across voxels (\nsd subj01), $r$ is the voxel-pattern correlation with the measured map, and bars average $r$ over 1{,}000 test images.}
\label{fig:teaser}
\par
\endgroup%
\vspace{\baselineskip}%
}]

\begingroup
\setlength{\parskip}{0pt}
\let\noemaEndAbstract\endabstract
\renewcommand{\endabstract}{%
  \unskip\space Our project page and code:
  \mbox{\url{https://ppwangyc.github.io/projects/noema}}.%
  \noemaEndAbstract}
\begin{abstract}

Models of the human brain are typically built and evaluated for individual goals: predicting measured responses to stimuli, decoding perceptual content, or completing a pattern of activity given partial input.
However, a true model of the brain should possess all these capabilities, rather than requiring a specific system for each.
Here, we introduce \ours, an architecture that unifies these tasks by treating them as different conditional predictions of a single model.
\ours is a promptable model that uses one shared Transformer encoder and decoder.
Trained separately on two 7T fMRI datasets, \ours achieves the highest encoding and image-conditioned completion scores among the evaluated models, while using fewer optimizer updates than training a separate specialist for each task.
Once trained, \ours can serve as a digital visual brain for experiments that are costly or impractical to run in humans.
For example, given any image, \ours simulates how the other regions respond when the activity it predicts for one region is perturbed, without recording new data.
The responses generated this way reproduce the between-region correlations measured across repeated viewings of each image more closely than those of a ridge regression baseline perturbed in the same way.
These results suggest that \ours could be used to screen hypotheses about interactions between brain regions in silico.
\end{abstract}
\par
\endgroup
\section{Introduction}
\label{sec:intro}

An image evokes activity across many brain regions through the brain's own computation~\cite{allen2022massive}.
A \emph{digital visual brain} approximates this computation with a model accurate enough to be queried in place of the brain wherever its activity is unrecorded, costly to measure, or impossible to manipulate ~\cite{wang2025foundation,dascoli2026tribev2,luo2025surrogate}. 
Such a model must answer several questions about the same stimulus--brain system: what neural activity an image evokes (encoding), what image content the activity carries (decoding), and how unmeasured regions respond given measured ones (region completion). All three are predictions from the same joint distribution of images and brain activity, and differ only in which part is given.
Just as one brain produces all of this activity, a single model of this distribution should answer all three prompts, rather than requiring a separate system for each.

Existing models, however, treat these three questions as separate problems.
Visual encoders predict responses from images~\cite{kay2008identifying,naselaris2011encoding,adeli2025transformer}, decoders recover image representations or text from responses~\cite{scotti2024mindeye2,xia2024umbrae,qiu2025mindllm}, and voxel-to-voxel models predict one region from another~\cite{mell2021voxel}.
Recent systems combine encoding and decoding~\cite{mai2026neuroflow,wu2026brainjanus,mindomni2026}, but none are evaluated on completing unmeasured regions from measured ones. 
Measured regions are informative for this completion because the responses of different brain regions fluctuate together from trial to trial~\cite{rissman2004measuring,semedo2019cortical}. 
These fluctuations cannot be predicted from the image, which is the same each time a participant sees it (\cref{fig:teaser}c).

We propose \ours\footnote{\emph{No\=ema} (Greek, ``that which is thought or perceived'') denotes the content of a perceptual experience in phenomenology.} as a step toward such a digital visual brain.
Following multimodal masked modeling~\cite{mizrahi20234m,bachmann2022multimae}, we train a single shared Transformer encoder and decoder on images, fMRI responses, and captions, and each task specifies which of them are given and which are predicted (\cref{fig:teaser}).
Given an image, \ours predicts the evoked fMRI responses.
Given fMRI responses, it identifies the seen image among candidates or describes it in a caption.
Given activity in some brain regions, alone or together with the image, it predicts the remaining regions.

We evaluate \ours on two 7T fMRI datasets, \laion and \nsd, training a separate model on each.
We first show that \ours achieves the highest mean encoding and image-conditioned completion scores among the evaluated models on both datasets, and that it also leads in fMRI-to-image retrieval and fMRI-to-caption generation on \laion (\cref{tab:main}).
Moreover, we show that \ours reaches these scores with fewer optimizer updates than training a separate specialist for each task.

To test whether \ours generalizes beyond its training images, as it must due to the synthetic stimuli common in vision experiments, we apply it to out-of-distribution (OOD) images excluded from training.
Combining an OOD image with measured activity in primary visual cortex (V1) predicts the remaining regions with a signed $R^2$ of $0.422$, compared with $0.235$ from the image alone and $0.321$ from V1 alone.
Finally, because the trial-to-trial fluctuations that brain regions share are used to study how the regions interact, we use \ours to simulate these fluctuations for an image, without any fMRI recording of that image.
Perturbing the activity that \ours predicts for one region yields between-region correlations closer to those in repeated fMRI than ridge regression does, with $8.6$\% lower error on \laion and $25.6$\% on \nsd.
Taken together, these results suggest that \ours is a step toward a digital visual brain that can be queried with images, brain measurements, or both.

In summary, the main contributions of this work include:
\begin{itemize}
\item \ours: a unified model toward a digital visual brain that answers multiple tasks with one promptable model, and achieves the highest mean encoding and image-conditioned completion scores on two 7T fMRI datasets.
\item Generalization beyond the training images: on out-of-distribution stimuli, including the synthetic patterns common in vision experiments, \ours combines measured V1 activity with the image to predict the remaining regions better than either input alone, without further training.
\item In silico perturbation experiments that are largely impossible in humans: for any image, \ours predicts how the other regions respond when one region's activity is perturbed; these predictions match the between-region co-variation in repeated fMRI more closely than the strongest available baseline and yield testable hypotheses about how brain regions interact.
\end{itemize}

\section{Related work}
\label{sec:related}

\paragraph{Visual encoding and decoding.}
Encoding models predict voxel responses from visual features~\cite{kay2008identifying,naselaris2011encoding,wang2023better,conwell2024large}, with nonlinear readouts~\cite{adeli2025transformer} and large-scale training~\cite{dascoli2026tribev2} extending accuracy and coverage.
Encoding models have also been used to search for stimuli and to characterize regional
selectivity~\cite{luo2023braindive,luo2024brainscuba,gifford2025rnc}; and a foundation model of mouse visual cortex predicts responses to new stimulus types~\cite{wang2025foundation}.
Decoding reverses the direction, mapping fMRI to image representations, reconstructed images, or language~\cite{scotti2024mindeye2,wang2024mindbridge,xia2024umbrae,qiu2025mindllm}.
Stimulus content can also be accessed through NEURONA's compositional semantic queries, grounded in fMRI representations~\cite{wang2026neurona}.
For image reconstruction, diffusion priors can produce results more realistic than the decoded information supports~\cite{mayo2024brainbits,shirakawa2025spurious}.
We therefore evaluate image decoding by retrieval, which scores decoded features directly.

\paragraph{Shared models and conditional prediction.}
4M and MultiMAE learn multiple mappings within one network by specifying observed and target tokens~\cite{mizrahi20234m,bachmann2022multimae}.
Task-specific masks similarly define prediction queries for spiking activity~\cite{zhang2024mtm,zhang2025neds}, while BrainLM pretrains on fMRI alone~\cite{ortegacaro2024brainlm}.
NeuroFlow, BrainJanus, and Mind-Omni combine brain encoding and decoding~\cite{mai2026neuroflow,wu2026brainjanus,mindomni2026}.
\ours additionally completes unmeasured regions from measured ones, with or without the image, in one shared encoder and decoder.
Its region-preserving tokens let whole regions provide context or become prediction targets.

In a shared network, gradients from different objectives can compete~\cite{standley2020tasks,chen2018gradnorm}.
Whereas 4M uses cross-entropy for every modality~\cite{mizrahi20234m}, \ours combines regression, contrastive, and language losses.
To balance tasks, Uni-Perceiver v2 rescales task gradients within shared AdamW statistics~\cite{li2023uniperceiverv2}; AdaTask instead maintains task-specific statistics~\cite{yang2023adatask}.
We follow AdaTask with one query per batch, so each task's adaptive update uses its own gradient history while all tasks train the same weights.

\paragraph{Relationships between brain regions.}
A fundamental question in systems neuroscience is how neural activity is coordinated across brain regions.~\cite{friston2011functional,bassett2017network,fox2007spontaneous}.
In fMRI, these relationships are quantified through beta-series correlations~\cite{rissman2004measuring} and tested through voxel-to-voxel prediction~\cite{mell2021voxel}, a form of the region completion that \ours performs.
In neuronal populations, trial-to-trial covariation relates responses across cells~\cite{cohen2011measuring}, and communication subspaces distinguish local patterns from those predictive of activity elsewhere~\cite{semedo2019cortical,srinath2021attention}.
Recordings paired with microstimulation link such covariation to downstream responsiveness~\cite{ruff2016attention}, but stimulating one region while recording others is impossible in humans.
Because \ours also completes regions conditioned on the image, we can perturb one region's input while holding the image fixed, an in silico counterpart of such experiments.

\section{Method}
\label{sec:method}

\begin{figure*}[t]
\centering
\includegraphics[width=\textwidth]{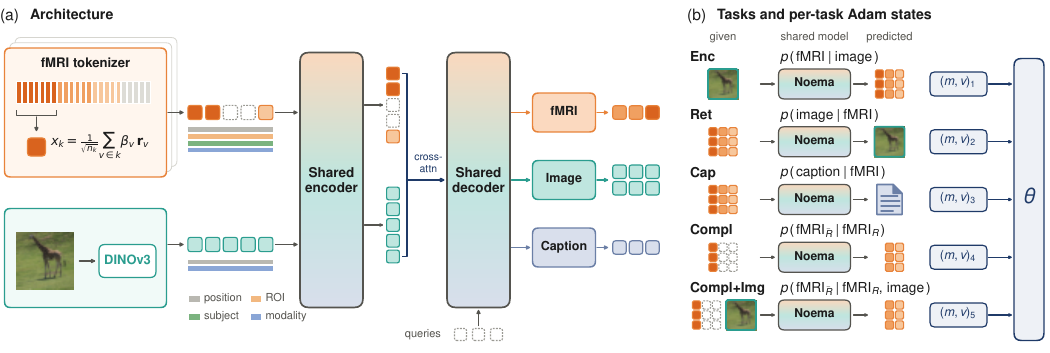}
\caption{\textbf{Architecture and training of \ours.}
(a) fMRI tokens combine voxels within each region using voxel-specific read vectors $\mathbf r_v$ (\cref{eq:fmri_read}), and image tokens contain frozen DINOv3 patch features.
Colored bars denote position, ROI, subject, and modality embeddings for fMRI, and position and modality embeddings for images.
The encoder receives observed tokens only, and dashed tokens are withheld.
The shared decoder cross-attends to the encoder output to predict queried voxels, image features, or captions.
(b) Each batch trains one of five tasks; $R$ denotes source regions and $\bar R$ their complement.
All tasks update shared weights $\theta$, using separate AdamW moments $(m,v)_t$ for each task $t$.}
\label{fig:method}
\end{figure*}

\ours is a single promptable model that encodes the available image and fMRI inputs and decodes the requested outputs with a shared Transformer encoder and decoder (\cref{fig:method}). 

\subsection{Tasks as conditional queries}
\label{sec:tasks}
For participant $s$, each example pairs a single-trial response $\bm\beta\in\mathbb{R}^{V_s}$ with an image and human captions.
The image is represented by the frozen final-layer patch features of \mbox{DINOv3} ViT-Small, $\mathbf z\in\mathbb{R}^{196\times384}$~\cite{simeoni2025dinov3}.
A query specifies which inputs are observed and which outputs to predict.
Then, an encoder predicts all modeled voxels from the image; brain-to-image retrieval predicts features for gallery search, and brain-to-caption generation produces text from brain responses.
Cross-region completion (\xreg) predicts all voxels outside the observed source regions, while image-conditioned completion (\xregimg) also receives the image.
Sources and targets are disjoint within a participant.
Captions serve only as targets, matching both datasets' experiments in which participants viewed images without accompanying descriptions.

\subsection{Region-preserving fMRI tokenization}
\label{sec:fmri_tokenizer}
To support regional queries, our tokenizer preserves region boundaries and voxel identity.
\paragraph{Regional grouping.}
We assign each voxel to one region of interest (ROI) and divide each ROI into groups of at most $80$ voxels.
Groups never cross ROI boundaries.
For regional queries, we expose or withhold all groups belonging to an ROI together.

\paragraph{Voxel-specific read and write maps.}
Each voxel $v$ has learned read and write vectors $\mathbf r_v,\mathbf w_v\in\mathbb R^d$, with $d=384$.
For group $\mathcal V_k$, the input token is
\begin{equation}
\label{eq:fmri_read}
\mathbf x_k=\mathrm{LN}\!\left(
\frac{\sum_{v\in\mathcal V_k}\beta_v\mathbf r_v}{\sqrt{|\mathcal V_k|}}
+\mathbf e_k\right),
\end{equation}
where LN is layer normalization and $\mathbf e_k$ sums learned position, ROI, subject, and modality embeddings.
To predict a target group, \ours's decoder receives a query that contains its identity but no measured response,
\begin{equation}
\label{eq:fmri_write}
\begin{aligned}
\mathbf q_k &= \mathrm{LN}(\mathbf e^{\rm mask}+\mathbf e_k),\\
\hat\beta_v &= \mathbf w_v^\top\mathrm{LN}(\mathbf h_k),
\quad v\in\mathcal V_k,
\end{aligned}
\end{equation}
where $\mathbf e^{\rm mask}$ is a learned mask embedding and $\mathbf h_k$ is the decoder state for $\mathbf q_k$.
Each decoder state serves one group, but every voxel has its own read and write vectors.
These vectors, fMRI position embeddings, and subject embeddings are participant-specific; all remaining parameters are shared.
\Cref{tab:ablation_components} tests voxel mappings and identity embeddings separately.
Grouping therefore shortens the sequence without tying different voxels' input or output mappings.

\subsection{Shared encoder and decoder}
\label{sec:shared}
\paragraph{Images and captions.}
Here, image patches receive a linear projection and learned position and modality embeddings, while caption tokens use learned word and position embeddings and are input to only the decoder.
We sample one human caption per training example.

\paragraph{Multimodal prediction.}
Following 4M~\cite{mizrahi20234m}, \ours's encoder processes observed tokens, and the decoder cross-attends to their representations.
For image-conditioned completion, \ours's encoder receives image patches and observed ROI tokens, and the decoder queries identify the withheld voxel groups to predict.
We let fMRI and image targets use self-attention among output queries, while captions use causal self-attention for autoregressive generation.
The output heads are voxel write vectors for fMRI, an MLP for image features, and a vocabulary projection for captions.
Only these heads and token embeddings depend on the modality, so changing the query changes the context and targets while retaining the shared encoder and decoder.

\begin{table*}[t]
\centering
\caption{\textbf{Multi-task performance.}
Encoding (Enc) and region completion without or with the image (\xreg, \xregimg) report mean voxelwise signed \rsq, image retrieval reports 300-way top-1 accuracy (\%), and captioning reports PTB-tokenized CIDEr ($\times100$).
Entries are means across participants with standard deviations as subscripts, bold marks the best mean in each column, and a dash marks a task that the method does not support.
\#models counts the separately trained models that a method uses on a dataset, and \ours (single-task) comprises five specialists, one per task.
All scores use repeat-averaged test responses, and per-participant results are given in \cref{app:per_subject}.}
\label{tab:main}
\small
\setlength{\tabcolsep}{4pt}
\resizebox{\ifdim\width>\textwidth\textwidth\else\width\fi}{!}{%
\begin{tabular}{@{}l cccccc@{\hspace{12pt}}cccccc@{}}
\toprule
 & \multicolumn{6}{c}{\nsd (4 participants)} & \multicolumn{6}{c}{\laion (5 participants)} \\
\cmidrule(lr){2-7}\cmidrule(l){8-13}
 & & Enc & \multicolumn{2}{c}{Decoding} & \xreg & \xregimg & & Enc & \multicolumn{2}{c}{Decoding} & \xreg & \xregimg \\
\cmidrule(lr){4-5}\cmidrule(lr){10-11}
Method & \#models & $R^2\uparrow$ & \makecell{Image\\ret.$\uparrow$} & CIDEr$\uparrow$ & $R^2\uparrow$ & $R^2\uparrow$ & \#models & $R^2\uparrow$ & \makecell{Image\\ret.$\uparrow$} & CIDEr$\uparrow$ & $R^2\uparrow$ & $R^2\uparrow$ \\
\midrule
Ridge (matched) & 224 & .159\sdv{.039} & 55.0\sdv{9.1} & 36.5\sdv{3.2} & .288\sdv{.014} & .258\sdv{.022} & 357 & .292\sdv{.009} & 28.3\sdv{6.3} & 4.0\sdv{0.2} & .347\sdv{.005} & .374\sdv{.011} \\
GNet~\cite{styves2023gnet} & 36 & .130\sdv{.032} & -- & -- & -- & -- & 45 & .200\sdv{.028} & -- & -- & -- & -- \\
NeuroFlow~\cite{mai2026neuroflow} & 4 & .108\sdv{.030} & 83.6\sdv{8.1} & -- & -- & -- & 5 & .111\sdv{.023} & 62.8\sdv{8.7} & -- & -- & -- \\
MindEye2~\cite{scotti2024mindeye2} & 4 & -- & 98.2\sdv{1.9} & -- & -- & -- & 1 & -- & 91.0\sdv{7.3} & -- & -- & -- \\
UMBRAE~\cite{xia2024umbrae} & 1 & -- & -- & 53.5\sdv{3.3} & -- & -- & 1 & -- & -- & 7.1\sdv{0.3} & -- & -- \\
MindLLM~\cite{qiu2025mindllm} & 1 & -- & -- & 49.9\sdv{2.3} & -- & -- & 1 & -- & -- & 5.4\sdv{0.4} & -- & -- \\
\ours (single-task) & 5 & .167\sdv{.038} & \textbf{98.6}\sdv{1.6} & \textbf{64.7}\sdv{3.3} & .292\sdv{.015} & .362\sdv{.016} & 5 & .298\sdv{.009} & 95.8\sdv{5.1} & 9.4\sdv{0.6} & \textbf{.348}\sdv{.006} & .487\sdv{.013} \\
\textbf{\ours} & 1 & \textbf{.174}\sdv{.041} & 98.0\sdv{2.3} & 58.9\sdv{2.6} & \textbf{.298}\sdv{.015} & \textbf{.381}\sdv{.016} & 1 & \textbf{.325}\sdv{.025} & \textbf{96.3}\sdv{4.9} & \textbf{10.6}\sdv{0.2} & .342\sdv{.006} & \textbf{.501}\sdv{.014} \\
\bottomrule
\end{tabular}}
\end{table*}

\begin{table*}[t]
\centering
\caption{\textbf{Effect of joint training across tasks.}
Each row trains a subset of the five tasks, and the last row is the fully trained \ours.
Retained tasks keep their update counts from joint training, and removed updates are not reassigned.}
\label{tab:task_ablation}
\small
\setlength{\tabcolsep}{2.5pt}
\resizebox{\ifdim\width>\textwidth\textwidth\else\width\fi}{!}{%
\begin{tabular}{@{}lccccc@{\hspace{12pt}}ccccc@{}}
\toprule
 & \multicolumn{5}{c}{\nsd (4 participants)} & \multicolumn{5}{c}{\laion (5 participants)} \\
\cmidrule(lr){2-6}\cmidrule(l){7-11}
 & Enc & \multicolumn{2}{c}{Decoding} & \xreg & \xregimg & Enc & \multicolumn{2}{c}{Decoding} & \xreg & \xregimg \\
\cmidrule(lr){3-4}\cmidrule(lr){8-9}
Variant & $R^2\uparrow$ & \makecell{Image\\ret.$\uparrow$} & CIDEr$\uparrow$ & $R^2\uparrow$ & $R^2\uparrow$ & $R^2\uparrow$ & \makecell{Image\\ret.$\uparrow$} & CIDEr$\uparrow$ & $R^2\uparrow$ & $R^2\uparrow$ \\
\midrule
Decoding only & -- & 97.8\sdv{2.4} & 61.1\sdv{5.4} & -- & -- & -- & 93.9\sdv{7.6} & 10.7\sdv{0.4} & -- & -- \\
Brain prediction only & .174\sdv{.041} & -- & -- & .299\sdv{.015} & .383\sdv{.016} & .315\sdv{.025} & -- & -- & .343\sdv{.007} & .498\sdv{.015} \\
w/o image decoding & .176\sdv{.041} & -- & 58.0\sdv{3.9} & .298\sdv{.015} & .382\sdv{.017} & .319\sdv{.022} & -- & 9.5\sdv{0.2} & .344\sdv{.007} & .500\sdv{.014} \\
w/o \xreg & .173\sdv{.042} & 98.5\sdv{1.7} & 54.3\sdv{6.6} & .149\sdv{.009} & .375\sdv{.017} & .319\sdv{.025} & 94.8\sdv{6.2} & 10.5\sdv{0.1} & .212\sdv{.003} & .493\sdv{.015} \\
w/o \xregimg & .163\sdv{.040} & 98.2\sdv{2.0} & 62.9\sdv{3.4} & .289\sdv{.014} & .174\sdv{.039} & .300\sdv{.021} & 95.5\sdv{5.6} & 9.7\sdv{0.6} & .338\sdv{.006} & .317\sdv{.020} \\
\midrule
\textbf{\ours} & .177\sdv{.041} & 98.3\sdv{1.9} & 58.9\sdv{4.5} & .298\sdv{.015} & .382\sdv{.016} & .326\sdv{.026} & 96.0\sdv{5.0} & 11.2\sdv{0.7} & .342\sdv{.006} & .502\sdv{.015} \\
\bottomrule
\end{tabular}}
\end{table*}

\begin{table*}[t]
\centering
\caption{\textbf{Ablations of optimization and model components.}
(a) compares a shared AdamW state with task-specific states, (b) removes one identity embedding at a time, and (c) shares the voxel read vectors, the write vectors, or both across tokens and participants, which also reduces capacity.}
\label{tab:ablation_components}
\small
\setlength{\tabcolsep}{2.5pt}
\resizebox{\ifdim\width>\textwidth\textwidth\else\width\fi}{!}{%
\begin{tabular}{@{}lccccc@{\hspace{12pt}}ccccc@{}}
\toprule
 & \multicolumn{5}{c}{\nsd (4 participants)} & \multicolumn{5}{c}{\laion (5 participants)} \\
\cmidrule(lr){2-6}\cmidrule(l){7-11}
 & Enc & \multicolumn{2}{c}{Decoding} & \xreg & \xregimg & Enc & \multicolumn{2}{c}{Decoding} & \xreg & \xregimg \\
\cmidrule(lr){3-4}\cmidrule(lr){8-9}
Variant & $R^2\uparrow$ & \makecell{Image\\ret.$\uparrow$} & CIDEr$\uparrow$ & $R^2\uparrow$ & $R^2\uparrow$ & $R^2\uparrow$ & \makecell{Image\\ret.$\uparrow$} & CIDEr$\uparrow$ & $R^2\uparrow$ & $R^2\uparrow$ \\
\midrule
\multicolumn{11}{@{}l}{\emph{(a) AdamW state}} \\
Shared, clip 1.0 & .170\sdv{.038} & 98.6\sdv{1.6} & 38.8\sdv{6.3} & .290\sdv{.014} & .370\sdv{.016} & .321\sdv{.019} & 94.9\sdv{6.4} & 7.5\sdv{0.2} & .330\sdv{.007} & .486\sdv{.010} \\
Per-task, clip 1.0 & .178\sdv{.040} & 98.1\sdv{2.1} & 58.8\sdv{3.6} & .299\sdv{.015} & .383\sdv{.016} & .321\sdv{.024} & 95.9\sdv{5.3} & 10.2\sdv{0.5} & .343\sdv{.007} & .499\sdv{.014} \\
\midrule
\multicolumn{11}{@{}l}{\emph{(b) Identity embeddings}} \\
w/o ROI & .176\sdv{.041} & 98.2\sdv{2.1} & 58.3\sdv{4.6} & .297\sdv{.015} & .381\sdv{.016} & .323\sdv{.025} & 95.1\sdv{6.3} & 9.3\sdv{0.2} & .342\sdv{.006} & .499\sdv{.014} \\
w/o subject & .178\sdv{.041} & 98.0\sdv{2.2} & 62.3\sdv{4.4} & .298\sdv{.015} & .383\sdv{.016} & .321\sdv{.023} & 96.4\sdv{4.8} & 10.1\sdv{0.4} & .342\sdv{.006} & .499\sdv{.014} \\
w/o modality & .178\sdv{.039} & 98.2\sdv{2.0} & 59.0\sdv{4.0} & .298\sdv{.014} & .382\sdv{.016} & .326\sdv{.025} & 96.7\sdv{4.3} & 9.9\sdv{0.6} & .342\sdv{.006} & .502\sdv{.014} \\
\midrule
\multicolumn{11}{@{}l}{\emph{(c) Voxel read and write vectors}} \\
Shared read & .170\sdv{.039} & 97.9\sdv{2.3} & 53.0\sdv{2.8} & .249\sdv{.016} & .338\sdv{.019} & .292\sdv{.025} & 93.8\sdv{7.6} & 8.3\sdv{0.3} & .301\sdv{.009} & .456\sdv{.015} \\
Shared write & .166\sdv{.036} & 97.4\sdv{2.8} & 57.1\sdv{3.0} & .238\sdv{.015} & .318\sdv{.017} & .309\sdv{.018} & 94.5\sdv{7.0} & 8.9\sdv{0.3} & .312\sdv{.009} & .464\sdv{.010} \\
Both shared & .155\sdv{.037} & 97.7\sdv{2.5} & 50.2\sdv{3.1} & .202\sdv{.014} & .284\sdv{.017} & .278\sdv{.023} & 93.7\sdv{7.7} & 7.4\sdv{0.3} & .268\sdv{.011} & .426\sdv{.013} \\
\midrule
\textbf{\ours} & .177\sdv{.041} & 98.3\sdv{1.9} & 58.9\sdv{4.5} & .298\sdv{.015} & .382\sdv{.016} & .326\sdv{.026} & 96.0\sdv{5.0} & 11.2\sdv{0.7} & .342\sdv{.006} & .502\sdv{.015} \\
\bottomrule
\end{tabular}}
\end{table*}

\subsection{Multi-task training}
\label{sec:multitask}
Each optimization step uses one task and a batch of single trials from one participant, and repeats are averaged only for evaluation.
We use mean squared error for fMRI, bidirectional MixCo~\cite{scotti2023mindeye,scotti2024mindeye2} for image retrieval, and token cross-entropy for captions.
Completion training samples sets of whole source ROIs, while evaluation exposes one ROI and predicts the rest.
Sampling schedules, augmentation, optimizer settings, and other training details are given in \cref{app:implementation}.

\paragraph{Task-specific optimization.}
\label{sec:task_optimizer}
During multi-task training, the regression, contrastive, and language objectives produce gradients of different scales.
If these gradients share one set of AdamW statistics, the gradients of one task change the adaptive steps of the other tasks.
Following AdaTask~\cite{yang2023adatask}, we give each task $t$ its own AdamW moments $(\mathbf m_t,\mathbf v_t)$ and bias-correction counts, while all tasks update one shared set of weights $\bm\theta$ (\cref{fig:method}b).
At each step, only the active task's moments and counts advance, so each task's adaptive update reflects its own gradient history. Additionally, we clip gradients to a global norm of $0.1$.
The separate states add optimizer memory but no model parameters and no additional gradient computations.

\section{Experiments}
\label{sec:experiments}

\subsection{Experimental setup}
\paragraph{Data and protocol.}
We train separate models on two 7T datasets.
\laion~\cite{laionfmri2026} provides GLMsingle responses~\cite{prince2022glmsingle} from five participants, each with 4{,}712 training images and 1{,}121 shared test images.
For \nsd~\cite{allen2022massive}, we use four participants from the MindEye2 release~\cite{scotti2024mindeye2}, with 9{,}000 training images per participant and 1{,}000 shared test images.
Training uses individual trials, and evaluation averages repeated responses before one forward pass.

\paragraph{Metrics and baselines.}
We score brain predictions by voxelwise signed $R^2=\mathrm{sign}(r)r^2$, with $r$ computed across images, retrieval by 300-way top-1 accuracy~\cite{scotti2024mindeye2}, and captions by PTB-tokenized CIDEr scaled by 100~\cite{vedantam2015cider}.
Completion scores are averaged over single-source-region queries.
For every task, we compare \ours with a matched single-trial ridge baseline and with a single-task specialist from the \ours model family, trained on that task alone with a task-specific recipe.
Moreover, we compare against representative prior works including GNet~\cite{styves2023gnet}, NeuroFlow~\cite{mai2026neuroflow}, MindEye2~\cite{scotti2024mindeye2}, UMBRAE~\cite{xia2024umbrae}, and MindLLM~\cite{qiu2025mindllm} on their supported tasks (\cref{app:evaluation,app:baselines}).
\begin{figure*}[t]
\centering
\includegraphics[width=\textwidth]{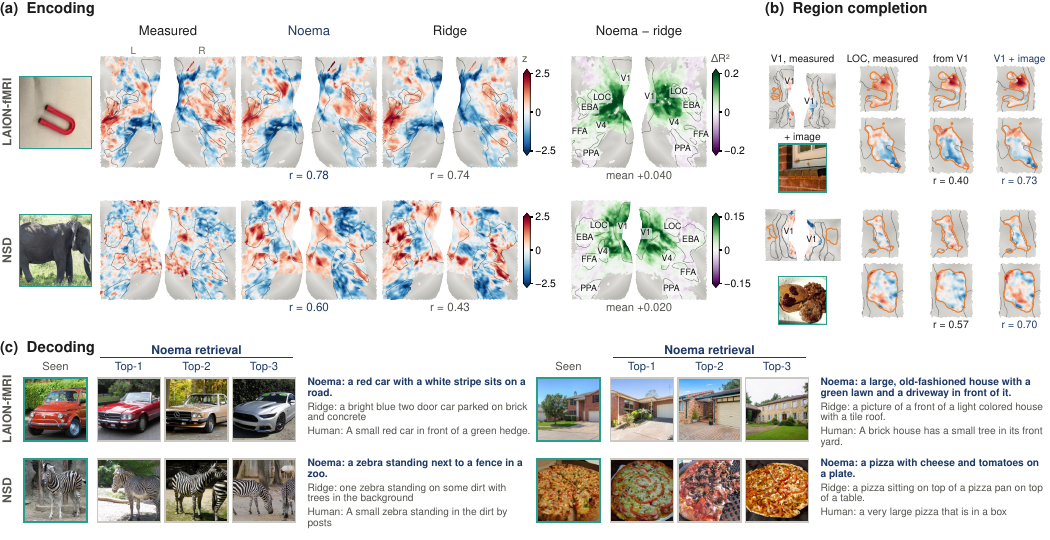}
\caption{\textbf{Qualitative predictions on test images.}
Rows show \laion sub-01 and \nsd subj01.
(a) Response maps show activity for one test image. The adjacent $\Delta R^2$ map shows the \ours-minus-ridge difference in voxelwise signed \rsq computed over all test images.
(b) LOC is predicted from measured V1, without or with the image.
(c) Retrieved images, from galleries without the seen images using fMRI, are shown with \ours, ridge, and human captions.
Response maps are z-scored across voxels, and $r$ is the voxel-pattern correlation with the measured map.}
\label{fig:qualitative}
\end{figure*}

\begin{figure}[!t]
  \centering
  \includegraphics[width=\columnwidth]{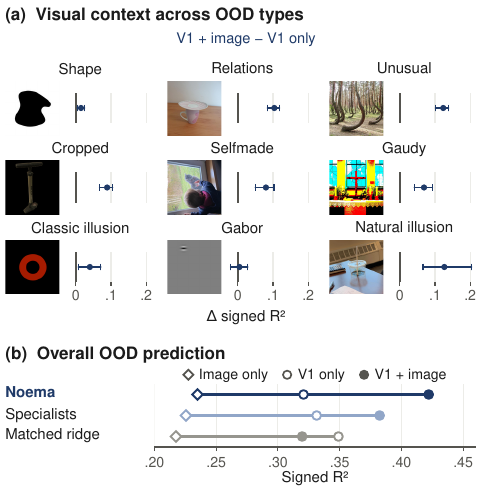}
  \caption{\textbf{Combining V1 and the image on OOD stimuli.}
  (a) Points show gains in signed \rsq from adding the image to measured V1 for each stimulus type, with descriptive 95\% bootstrap intervals.
  (b) Predictions from the image, V1, or both are scored on the same voxels outside V1 across all OOD images (\cref{app:ood}).}
  \label{fig:ood_categories}
\end{figure}

\begin{figure*}[t]
\centering
\includegraphics[width=\textwidth]{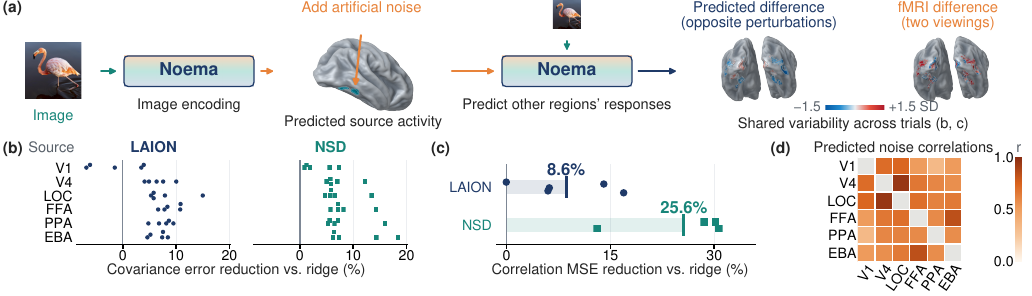}
\caption{\textbf{Virtual regional perturbations from a single image.}
(a) \ours predicts source activity from an image. We add artificial noise and query \ours with the perturbed activity and the same image to predict other regions. Maps compare opposite model perturbations and two fMRI viewings.
(b,c) Simulated variability is scored against repeated fMRI, pooling within-image estimates over test images. Points show the percent reduction in error relative to ridge: (b) target-voxel covariance for each source--target pair, and (c) the 15 between-region correlations for each participant.
(d) Predicted noise correlations among six visual regions for one \laion participant.}
\label{fig:noema-neuroscience}
\end{figure*}

\subsection{Multi-task performance}
\ours achieves the highest mean encoding and image-conditioned completion scores on both datasets (\cref{tab:main}).
Its encoding gains over ridge are largest in V1 to V3 (\cref{app:roi_encoding}).
On \laion, \ours also has the highest mean retrieval and caption scores, exceeding specialist means on four of five tasks. Its gains over ridge on these tasks hold in every participant.

\label{sec:xreg}
On \laion brain-only completion, \ours trails ridge and the specialist by at most $0.006$, although ridge fits a separate model for each participant and source region, which amounts to more than 300 models.
Unlike ridge, with the image also given, \ours performs best on both datasets, rising from $0.342$ to $0.501$ on \laion and from $0.298$ to $0.381$ on \nsd, which indicates that it learns how the image and the measured responses jointly predict other regions. On \nsd, \ours exceeds ridge on all five tasks, while the specialists lead retrieval, which is near ceiling, and captioning, where \ours still scores above the evaluated prior works on both datasets. Moreover, \ours reaches these scores with $3.1\times$ fewer optimizer updates on \laion and $1.6\times$ fewer on \nsd than training a separate specialist for each task (\cref{app:budget}).

\subsection{Joint training and model design}
\paragraph{Transfer across tasks.}
To test whether training on some tasks helps the others, we remove tasks from joint training while preserving each retained task's update count (\cref{tab:task_ablation}). Joint training improves encoding relative to training on brain prediction alone, and retrieval relative to training on decoding alone, on both datasets.
Image-conditioned completion drives most of the encoding gain, removing it lowers encoding from $0.326$ to $0.300$ on \laion and from $0.177$ to $0.163$ on \nsd, with a drop in every participant.
Removing brain-only completion lowers encoding by only $0.007$ and $0.004$.

\paragraph{Separate optimizer statistics.}
At the same clipping threshold, task-specific AdamW states improve captioning and both completion tasks on both datasets (\cref{tab:ablation_components}a).
CIDEr rises from $7.5$ to $10.2$ on \laion and from $38.8$ to $58.8$ on \nsd, while retrieval improves on \laion and decreases slightly on \nsd.
The full approach also lowers the clipping threshold, whose effect we test separately and can be seen in \cref{app:ablations_training,app:nsd_ablations}.

\paragraph{Voxel mappings and embeddings.}
Sharing the voxel read or write vectors across tokens and participants lowers all scores on both datasets (\cref{tab:ablation_components}c), although sharing also reduces capacity.
In contrast, removing ROI, subject, or modality embeddings has smaller, task-dependent effects (\cref{tab:ablation_components}b). 
Because identity cues remain in the voxel mappings, position embeddings, and ROI grouping, these deletions measure only each embedding's added value.

\subsection{Qualitative predictions}
\Cref{fig:qualitative} shows how both \ours and standard ridge models answer spatial queries (encoding and completion) and semantic queries (retrieval and captioning) for example test images. \ours's encoding predictions reproduce the broad spatial response pattern. Given the same measured V1 response, adding the image improves the completion of the lateral occipital complex (LOC).
In the displayed examples, retrieved neighbors from galleries excluding test images and generated captions recover the seen object (construction and further examples in \cref{app:figures,app:qualitative-more}).

\section{\ours as a digital visual brain}
\label{sec:analyses}
Once trained, \ours can serve as a digital visual brain for experiments that are costly or impractical in humans. We test this potential by predicting responses to unfamiliar stimuli and simulating regional perturbations.

\subsection{Conditional prediction on OOD stimuli}
\label{sec:ood_queries}
Vision experiments in neuroscience often use synthetic stimuli unlike natural photographs~\cite{hubel1962receptive,dumoulin2008population}, so a digital brain must generalize beyond its training images~\cite{ratanmurty2021computational}.
The \laion OOD set contains synthetic patterns, illusions, and unusual natural scenes excluded from fitting and checkpoint selection~\cite{laionfmri2026}.
\ours exceeds ridge and specialist means on four of the five OOD tasks, with brain-only completion still below both (\cref{app:ood}).

A digital brain should also use measured activity when available: for participants seen in training, we predict responses outside V1 from an OOD image and its measured V1 activity (\cref{fig:ood_categories}).
For the same checkpoint, pooled signed $R^2$ is $0.235$ from the image and $0.321$ from V1; combining them gives $0.422$, above the matched ridge and specialist models.
Adding the image to V1 yields positive estimated gains in all nine stimulus types, though shapes and Gabor patterns gain little and the Gabor interval includes zero.
Thus, even for unfamiliar stimuli and without further training, \ours predicts unmeasured regions better from a partial measurement plus the image than from either alone.

\subsection{Virtual perturbations and shared variability}
\label{sec:cofluct}
Neuroscientists study how brain regions interact by stimulating one region and recording how the others respond~\cite{tolias2005mapping,ekstrom2008bottom}, but in humans such experiments are largely limited to noninvasive stimulation or to patients with implanted electrodes~\cite{ruff2006concurrent,keller2014mapping}. Instead, neuroscientists often rely on trial-to-trial variability as a natural random perturbation: responses to repeated presentations of the same stimulus fluctuate, and how these fluctuations co-vary across regions is used to study their interactions~\cite{rissman2004measuring,cohen2011measuring,semedo2019cortical}.

\ours lets us perform virtual regional perturbations from a single image~\cite{luo2025surrogate}.
It first predicts \emph{source} activity from the image.
We add artificial noise to this prediction and query the same model for responses in other regions while keeping the image fixed (\cref{fig:noema-neuroscience}a).
This requires no fMRI recording for the image.
We study six regions: V1, V4, LOC, the fusiform face area (FFA), parahippocampal place area (PPA), and extrastriate body area (EBA).

The experiment needs to predict one region's fMRI activity (the source) from an image, and another region's activity (the target) from the image and the perturbed source. \ours makes both predictions with a single model.
Ridge regression is widely used for encoding and cross-region prediction~\cite{naselaris2011encoding,dupre2022feature,mell2021voxel}. On encoding alone, it outperforms the prior encoders GNet and NeuroFlow on both datasets (\cref{tab:main}), and it is the only external baseline evaluated on region completion. Our reference pipeline therefore chains two ridge models, one for each step. Both pipelines are frozen and receive identical noise samples around their own predicted source activity (\cref{sec:neuroscience-probes}).

Random source perturbations play the role of trial-to-trial variability, so we can compare them with the variability recorded across repeated viewings of the same image.
Shared fluctuations can reflect variable inputs and their transformation by neural circuits~\cite{doiron2016mechanics}. If \ours captures how regions interact, random source perturbations should produce target fluctuations with the same structure.
Varying source noise at a fixed image generates simulated trials, which we compare with fMRI at two scales: within-region covariance and between-region correlation.
For both simulations and recordings, we estimate variability within each image, then pool across 1{,}121 test images in five \laion participants (4-12 viewings each) or 1{,}000 shared images in four \nsd participants (three viewings each).

\paragraph{Within-region coupling.}
Within a region, fluctuations shared across voxels matter: they affect fMRI decoding~\cite{bejjanki2017noise}, and in neuronal recordings they help explain the behavioral effects of microstimulation~\cite{srinath2026structure}.
We perturb one region and compare the target region's covariance across independent simulated trials with its covariance across recorded trials.
Diagonal entries measure voxel variance; off-diagonal entries measure how voxel pairs vary together.
Across 30 directed pairs, \ours reduces normalized covariance error relative to ridge by an average of 6.0\% on \laion and 7.5\% on \nsd (\cref{fig:noema-neuroscience}b).
Error falls for 27 of 30 pairs on \laion and all 30 on \nsd. The three exceptions start in V1 and target FFA, PPA or EBA.

\paragraph{Between-region coupling.}
Between-region fluctuations are used to characterize functional connectivity in fMRI~\cite{rissman2004measuring} and shared activity in neuronal recordings~\cite{semedo2019cortical}.
The six-region noise-correlation map relates regional means across repeated viewings of each image.
After perturbing each region in turn, we remove the trial mean within each image and source condition, pool covariances over images and conditions, and convert the pooled matrix to correlations (\cref{fig:noema-neuroscience}d).
Across all 15 edges, \ours reduces correlation MSE relative to ridge by 8.6\% on \laion and 25.6\% on \nsd, averaged over participants (\cref{fig:noema-neuroscience}c).
Four of five \laion and all four \nsd participants improve; the remaining participant's error increases by 0.03\%.
Gains are less consistent for absolute covariance magnitude.

\ours also enables us to ask what visual information is involved in a regional interaction.
Keeping the image fixed, we can shift source activity toward patterns associated with people or animals and predict changes elsewhere.
\Cref{sec:content-directed-queries} maps these content-dependent responses to generate hypotheses about feature-specific interactions between regions.

\section{Conclusion}
\label{sec:conclusion}

We introduce \ours as an initial step toward a digital visual brain with one promptable model. \ours combines encoding, image retrieval, captioning, and completion with or without image context in one encoder and decoder. Its fMRI tokens preserve voxel regional identity, and task-specific optimizer histories accommodate different losses.
The same trained model also predicts responses to OOD images and simulates how perturbing one region at a fixed image affects the others. Such \ours simulations could be used as a testbed to screen hypotheses about interactions between regions in silico before they are tested experimentally in humans.

\paragraph{Limitations.}
We note that each dataset uses its own model for known participants, and we leave transfer to new datasets or participants as a future direction.
We also highlight that shared fMRI variability can reflect response-estimation effects, and causal interpretations of model perturbations require experimental validation.

\section*{Acknowledgments}
This project was supported by the Stanford Institute for Human-Centered AI Hoffman-Yee Award and the Stanford Wu Tsai Neuroscience Institute Digital Brain Project. 

\section*{LLM Usage Statement}
We used Claude Code and Codex in this work.
For the research, these tools helped write, debug, and test the training, evaluation, and analysis code, and launch and monitor experiments.
For the manuscript, they helped draft and revise the text, tables, and figures, and formatting.
The authors directed the study, verified the code, results, and writing, and take full responsibility for the paper.

{\small
\bibliographystyle{ieeenat_fullname}
\bibliography{references}
}

\clearpage
\StartSupplement
\maketitlesupplementary
\appendix
\begingroup
\renewcommand{\putbib}[1][references]{}
\renewcommand{\dbltopfraction}{0.85}
\renewcommand{\topfraction}{0.85}
\renewcommand{\textfraction}{0.1}
\renewcommand{\dblfloatpagefraction}{0.8}
\renewcommand{\floatpagefraction}{0.8}
\makeatletter
\ifx\noema@buildpart\noema@part@supp
  \DeclareRobustCommand{\paperref}[1]{\cref*{#1}}
\else
  \DeclareRobustCommand{\paperref}[1]{\cref{#1}}
\fi
\makeatother
\section*{Overview}
We describe the details of our model training results, ablations, and additional analyses, which are shown in the following contents.

\paragraph{Data, evaluation, and baselines.}
\begingroup
\begin{itemize}
\setlength{\itemsep}{2pt}
\setlength{\parsep}{0pt}
\item \hyperref[app:implementation]{\textbf{\ref*{app:implementation}.} Implementation and data}
\item \hyperref[app:evaluation]{\textbf{\ref*{app:evaluation}.} Evaluation protocol}
\item \hyperref[app:baselines]{\textbf{\ref*{app:baselines}.} Baseline protocols}
\end{itemize}
\endgroup

\paragraph{Quantitative results and analysis protocols.}
\begingroup
\begin{itemize}
\setlength{\itemsep}{2pt}
\setlength{\parsep}{0pt}
\item \hyperref[app:per_subject]{\textbf{\ref*{app:per_subject}.} Per-participant results and budgets}
\item \hyperref[app:roi_encoding]{\textbf{\ref*{app:roi_encoding}.} Encoding by region}
\item \hyperref[app:ablations]{\textbf{\ref*{app:ablations}.} Ablation protocols}
\item \hyperref[app:cofluct]{\textbf{\ref*{app:cofluct}.} Image-conditioned perturbation queries}
\item \hyperref[app:ood]{\textbf{\ref*{app:ood}.} Out-of-distribution evaluation}
\end{itemize}
\endgroup

\paragraph{Figure construction, sources, and additional examples.}
\begingroup
\begin{itemize}
\setlength{\itemsep}{2pt}
\setlength{\parsep}{0pt}
\item \hyperref[app:figures]{\textbf{\ref*{app:figures}.} Construction of the example figures}
\item \hyperref[app:sources]{\textbf{\ref*{app:sources}.} Code and data sources}
\item \hyperref[app:qualitative-more]{\textbf{\ref*{app:qualitative-more}.} Additional qualitative examples}
\end{itemize}
\endgroup

\section{Implementation and data}
\label{app:implementation}

\paragraph{Trials and image splits.}
Each training example pairs an image with the fMRI response recorded on one viewing. We keep all viewings of an image in the same split and train a separate model on each dataset. Each \laion participant has 4{,}712 training images and 1{,}121 test images~\cite{laionfmri2026}. On \nsd the corresponding counts are 9{,}000 and 1{,}000~\cite{scotti2024mindeye2}. For the five benchmark tasks, we average a participant's repeated fMRI responses to each test image before making a prediction.

\paragraph{Voxels and regions.}
On \laion (sub-01, sub-03, sub-05, sub-06, and sub-07), we standardize each voxel's single-trial GLMsingle responses within each scanning session. We retain voxels in the released brain mask with a noise ceiling of at least 0.2. On \nsd (subj01, subj02, subj05, and subj07), we use the b3 single-trial responses from the MindEye2 release. We retain each participant's full \texttt{nsdgeneral} mask and standardize each voxel across sessions using its training mean and standard deviation.

For regional completion, each voxel must belong to a single region so that revealing one region leaves the target voxels hidden. Where masks overlap, we assign the voxel to the most specific region of interest (ROI). Modeled voxels outside all the ROI masks form an additional region. Including this group gives 33--35 regions per participant on \laion and 26--27 on \nsd.

\paragraph{Inputs and architecture.}
We group up to 80 voxels from the same region into an fMRI token. An image contributes 196 patch vectors of dimension 384 from the frozen final layer of DINOv3 ViT-Small~\cite{simeoni2025dinov3}. The shared encoder takes whichever of these tokens the task makes available. On a captioning trial, we sample one human description of the image as the target. We lowercase the caption, tokenize it with MPNet WordPiece, and keep up to 32 content tokens between the start and end tokens~\cite{song2020mpnet}.

The encoder and decoder each have two layers of width 384, six attention heads per layer, a feed-forward expansion factor of four, and dropout of 0.1. For fMRI, the decoder returns one state per queried voxel group. Projecting that state onto each voxel's learned write vector gives its predicted response. A three-layer MLP predicts image features for retrieval, and a learned vocabulary projection predicts the next token of a caption.

\paragraph{Sampling tasks and source regions.}
At each update we choose a task for a batch of 64 single trials from one participant. We sample tasks in proportion to their weights. Both datasets start with weights of 1 for encoding and captioning, 2 for retrieval, and 3 for image-conditioned completion. The initial weight for brain-only completion is 3 on \laion and 6 on \nsd. Training runs for 300 epochs on \laion and 600 on \nsd. The caption weight falls to 0.5 in the middle third of each run and to 0.25 in the final third. On \nsd the brain-only completion weight also falls to 3 in the final third.

For a completion batch, we next choose which regions the model can see. Given $R$ regions for that participant, we draw $u$ uniformly from $[\log 2,\log R)$ and set $k=\lfloor\exp u\rfloor$. We reveal $k$ whole regions sampled uniformly without replacement and predict all remaining voxels. At evaluation, revealing one region at a time lets us score each source separately.

\paragraph{Augmentation and losses.}
For encoding and image-conditioned completion, the target is a pattern of voxel responses. We pair trials by randomly permuting the batch and interpolate each pair's image features and responses with the same coefficient drawn from $\mathrm{Beta}(0.4,0.4)$. This keeps the two modalities paired after mixing. Brain-only completion uses the original trials. All three tasks minimize mean squared error with unit weight.

For retrieval, we keep the original images as candidates. We mix each brain response with its batch partner with probability 0.5, drawing the coefficient from $\mathrm{Beta}(0.15,0.15)$. Each contributing image receives target probability in proportion to its mixture weight. If an image occurs more than once in the batch, its repeats share its probability. We use bidirectional MixCo~\cite{scotti2023mindeye} with temperature 0.006 and unit loss weight. Captioning uses unmixed trials and token cross-entropy with weight 0.1.

\paragraph{Optimizer.}
Following AdaTask~\cite{yang2023adatask}, we keep separate optimizer statistics for each task while sharing the network weights. For a batch from task $t$, AdamW~\cite{loshchilov2018decoupled} updates that task's first and second moments, $\mathbf m_t$ and $\mathbf v_t$, for each parameter tensor with a gradient. Writing $\mathbf g_t$ for the gradient after clipping its global norm to 0.1, the update is

\begin{equation}
\label{eq:task_adamw}
\begin{aligned}
\mathbf m_t&\leftarrow\beta_1\mathbf m_t+(1-\beta_1)\mathbf g_t,\\
\mathbf v_t&\leftarrow\beta_2\mathbf v_t+(1-\beta_2)\mathbf g_t^2,\\
\bm\theta&\leftarrow(1-\eta\lambda)\bm\theta
-\eta\frac{\hat{\mathbf m}_t}{\sqrt{\hat{\mathbf v}_t}+\epsilon}.
\end{aligned}
\end{equation}
Hats denote bias correction using the number of updates that task $t$ has made to the tensor. We train in bfloat16 mixed precision with $(\beta_1,\beta_2)=(0.9,0.95)$. All tasks follow the same learning-rate schedule. After 220 steps of linear warmup, the base rate stays at $2\times10^{-4}$ through the first third of training, then decays along a cosine curve to one tenth of its peak. The per-voxel read and write vectors use three times the base rate throughout. In the update above, $\eta$ is the learning rate for the tensor and $\lambda$ is its weight decay. We set $\lambda=0.05$ for projection, attention, and MLP weight matrices and zero for biases, normalization parameters, embeddings, and per-voxel vectors.

\section{Evaluation protocol}
\label{app:evaluation}

\paragraph{Brain predictions.}
For encoding, we ask whether the model predicts which images elicit stronger or weaker responses in a given voxel. We compute Pearson's $r$ between the predicted and measured responses to the test images and report signed $R^2=\mathrm{sign}(r)r^2$. An anticorrelated prediction gives a negative score. We report these scores without noise-ceiling normalization.
We average the voxel scores over all modeled voxels for encoding. In regional completion, one source ROI is visible, so we score only the voxels outside it. Keeping both masks fixed when we add the image lets us compare the two predictions for exactly the same targets. We take each ROI in turn as the source and average the resulting scores with equal weight.

\paragraph{Image retrieval.}
In the reverse direction, we ask whether the image features predicted from fMRI identify the image the participant saw. For each participant, we draw a gallery of 300 distinct test images. Each image in that gallery serves in turn as the target, and we rank all candidates by their cosine similarity to the features predicted from its fMRI response.
Top-1 accuracy is the fraction of targets ranked first, averaged over 30 gallery draws (chance $1/300$). The ranking rule is the same across methods. \ours, the retrieval specialist, and ridge predict DINOv3 features, while NeuroFlow and MindEye2 use their native OpenCLIP ViT-bigG features~\cite{mai2026neuroflow,Radford2021LearningTV,scotti2024mindeye2}.

\paragraph{Captioning.}
We compare each predicted caption with human descriptions of the viewed image. The generative models decode greedily, while ridge selects a training-image caption (\cref{app:ridge}). We score both kinds of output using the COCO evaluator with PTB tokenization and report CIDEr~\cite{vedantam2015cider} in its \mbox{CIDEr-D} form, scaled by 100. The references cover all 1{,}121 \laion test images and the 982-image BrainHub subset of \nsd.

\begin{table}[t]
\centering
\caption{\textbf{Additional metrics on \laion.}
Retrieval is top-1 accuracy (\%) among all 1{,}121 test images. Caption scores are scaled by 100. We average over participants using the checkpoints from \paperref{tab:main}.}
\label{tab:app_extra_metrics}
\footnotesize
\setlength{\tabcolsep}{4pt}
\begin{tabular}{@{}lcccc@{}}
\toprule
Method & Retrieval & BLEU-4 & METEOR & ROUGE-L \\
\midrule
Ridge (matched) & 16.3 & 2.5 & 8.8 & 24.1 \\
NeuroFlow & 43.7 & -- & -- & -- \\
MindEye2 & 82.6 & -- & -- & -- \\
UMBRAE & -- & 5.8 & 9.1 & 28.6 \\
MindLLM & -- & 5.6 & 10.6 & 29.6 \\
\ours (single-task) & 92.0 & 6.7 & 11.0 & 30.9 \\
\textbf{\ours} & \textbf{92.7} & \textbf{8.0} & \textbf{11.9} & \textbf{32.4} \\
\bottomrule
\end{tabular}
\end{table}

On \laion, we also evaluate the same retrieval predictions against the full gallery of 1{,}121 test images and score captions with BLEU-4~\cite{papineni2002bleu}, METEOR~\cite{banerjee2005meteor}, and ROUGE-L~\cite{lin2004rouge} (\cref{tab:app_extra_metrics}). \ours leads on all four measures.

\paragraph{Comparisons across tasks and participants.}
All five \ours scores in \paperref{tab:main} come from one checkpoint per dataset. We select a checkpoint for each specialist on its own task and a regularization penalty for each ridge map. We fit the matched models on training trials and use only training images to build the ridge caption bank. Because we used the natural-image test scores during development to select checkpoints and penalties, comparisons on those images are exploratory. Each participant contributes equally to the reported mean, and the subscript gives the sample standard deviation across participants.

\section{Baseline protocols}
\label{app:baselines}

\subsection{Ridge regression}
\label{app:ridge}
Ridge regression gives a linear reference for each task. Following standard voxelwise modeling~\cite{kay2008identifying,naselaris2011encoding}, we fit the regressions separately for each participant using the same single trials and voxel masks as \ours.
For encoding, a regression maps the 75{,}264 flattened DINOv3 patch features to voxel responses~\cite{simeoni2025dinov3}. Reversing the mapping gives the feature prediction used for retrieval. For captioning, we represent each training image by the mean MPNet embedding of its human captions (\texttt{all-mpnet-base-v2}) and train ridge to predict that mean from fMRI~\cite{song2020mpnet}. Given a prediction, we retrieve the training image whose mean embedding is closest, then choose the caption of that image closest to the same prediction. Both searches use cosine similarity.

For regional completion, changing the source ROI changes both the input voxels and the voxels to predict. We fit two maps for each source ROI, both predicting all voxels outside it. The brain-only map (\xreg) takes the source voxels as input. The image-conditioned map (\xregimg) concatenates them with the image features. Across the five \laion participants, this gives 171 maps for brain-only completion and another 171 for image-conditioned completion. The corresponding counts on \nsd are 106 each. Adding three more maps per participant for encoding, retrieval, and captioning gives the totals of 357 and 224 in \paperref{tab:main}.
For each map, we standardize the input features using training statistics, scale the resulting vector by $1/\sqrt{d}$ for input dimension $d$, and select its penalty from $\{10^{-6},10^{-5},\ldots,10^3\}$.

\subsection{Task specialists}
\label{app:specialists}
The specialists let us compare joint training with fitting a separate network to each task. Each comes from the \ours family and uses the joint model's participants, trials, and evaluation protocol, with training and architecture tailored to its task.
For fMRI outputs, the encoding and image-conditioned completion specialists decode with cross-attention alone, and the encoding specialist adds an MLP output head. Both completion specialists observe multiple whole source ROIs in each training batch. The brain-only completion specialist uses a learning rate of $10^{-4}$. For text outputs, the caption specialist has its own caption decoder.
We compare the total training budgets of the five specialists and the joint model in \cref{app:budget}.

\subsection{External methods}
\label{app:external}
For the published models in \paperref{tab:main}, we evaluate the tasks each method supports using the scoring rules in \cref{app:evaluation}. On \nsd, GNet, NeuroFlow, and MindEye2 provide trained checkpoints, and we train the UMBRAE and MindLLM brain encoders on our split. On \laion, we train all five methods.

\begin{table*}[tp]
\centering
\caption{\textbf{Per-participant scores for the five tasks in \paperref{tab:main}.}
Each dataset uses its own models and test images. The summary columns give the mean and sample standard deviation across participants within each dataset.}
\label{tab:app_per_subject}
\footnotesize
\setlength{\tabcolsep}{3pt}
\begin{tabular}{@{}lccccc@{\hspace{10pt}}cccccc@{}}
\toprule
& \multicolumn{5}{c}{\nsd} & \multicolumn{6}{c}{\laion} \\
\cmidrule(lr){2-6}\cmidrule(l){7-12}
Method & subj01 & subj02 & subj05 & subj07 & Mean\,$\pm$\,s.d. & sub-01 & sub-03 & sub-05 & sub-06 & sub-07 & Mean\,$\pm$\,s.d. \\
\midrule
\multicolumn{12}{@{}l}{\emph{Enc, signed \rsq}} \\
Ridge (matched) & .163 & .170 & .198 & .106 & .159\,$\pm$\,.039 & .298 & .303 & .285 & .295 & .280 & .292\,$\pm$\,.009 \\
GNet & .145 & .147 & .148 & .082 & .130\,$\pm$\,.032 & .220 & .215 & .225 & .166 & .172 & .200\,$\pm$\,.028 \\
NeuroFlow & .108 & .115 & .140 & .068 & .108\,$\pm$\,.030 & .101 & .145 & .089 & .094 & .124 & .111\,$\pm$\,.023 \\
\ours (single-task) & .171 & .177 & .205 & .115 & .167\,$\pm$\,.038 & .309 & .307 & .291 & .293 & .291 & .298\,$\pm$\,.009 \\
\textbf{\ours} & .183 & .191 & .207 & .115 & .174\,$\pm$\,.041 & .337 & .355 & .335 & .306 & .293 & .325\,$\pm$\,.025 \\
\addlinespace[3pt]
\multicolumn{12}{@{}l}{\emph{Image ret.\ (\%)}} \\
Ridge (matched) & 60.9 & 58.8 & 58.7 & 41.5 & 55.0\,$\pm$\,9.1 & 32.7 & 34.7 & 31.0 & 20.6 & 22.5 & 28.3\,$\pm$\,6.3 \\
NeuroFlow & 91.2 & 88.6 & 81.3 & 73.2 & 83.6\,$\pm$\,8.1 & 69.8 & 70.3 & 67.1 & 53.0 & 53.6 & 62.8\,$\pm$\,8.7 \\
MindEye2 & 99.9 & 99.8 & 96.8 & 96.2 & 98.2\,$\pm$\,1.9 & 95.9 & 96.7 & 96.3 & 81.5 & 84.7 & 91.0\,$\pm$\,7.3 \\
\ours (single-task) & 100.0 & 99.9 & 97.2 & 97.1 & 98.6\,$\pm$\,1.6 & 99.6 & 99.6 & 99.5 & 89.0 & 91.6 & 95.8\,$\pm$\,5.1 \\
\textbf{\ours} & 100.0 & 100.0 & 96.2 & 95.9 & 98.0\,$\pm$\,2.3 & 99.7 & 99.8 & 99.8 & 89.4 & 92.8 & 96.3\,$\pm$\,4.9 \\
\addlinespace[3pt]
\multicolumn{12}{@{}l}{\emph{CIDEr}} \\
Ridge (matched) & 36.2 & 35.7 & 40.8 & 33.1 & 36.5\,$\pm$\,3.2 & 3.7 & 3.9 & 3.9 & 4.2 & 4.1 & 4.0\,$\pm$\,0.2 \\
UMBRAE & 53.3 & 50.5 & 58.2 & 52.0 & 53.5\,$\pm$\,3.3 & 6.7 & 7.4 & 7.4 & 6.9 & 7.1 & 7.1\,$\pm$\,0.3 \\
MindLLM & 52.5 & 48.5 & 51.0 & 47.5 & 49.9\,$\pm$\,2.3 & 5.5 & 6.0 & 5.0 & 5.4 & 5.3 & 5.4\,$\pm$\,0.4 \\
\ours (single-task) & 65.9 & 63.0 & 68.5 & 61.1 & 64.7\,$\pm$\,3.3 & 9.0 & 9.1 & 9.9 & 8.7 & 10.1 & 9.4\,$\pm$\,0.6 \\
\textbf{\ours} & 60.5 & 56.3 & 61.7 & 57.0 & 58.9\,$\pm$\,2.6 & 10.8 & 10.7 & 10.8 & 10.2 & 10.4 & 10.6\,$\pm$\,0.2 \\
\addlinespace[3pt]
\multicolumn{12}{@{}l}{\emph{\xreg, signed \rsq}} \\
Ridge (matched) & .273 & .283 & .305 & .291 & .288\,$\pm$\,.014 & .345 & .343 & .342 & .353 & .352 & .347\,$\pm$\,.005 \\
\ours (single-task) & .275 & .286 & .310 & .295 & .292\,$\pm$\,.015 & .349 & .341 & .343 & .354 & .353 & .348\,$\pm$\,.006 \\
\textbf{\ours} & .281 & .292 & .316 & .301 & .298\,$\pm$\,.015 & .342 & .335 & .337 & .349 & .349 & .342\,$\pm$\,.006 \\
\addlinespace[3pt]
\multicolumn{12}{@{}l}{\emph{\xregimg, signed \rsq}} \\
Ridge (matched) & .260 & .258 & .284 & .230 & .258\,$\pm$\,.022 & .383 & .380 & .366 & .383 & .359 & .374\,$\pm$\,.011 \\
\ours (single-task) & .357 & .364 & .383 & .345 & .362\,$\pm$\,.016 & .502 & .495 & .487 & .484 & .468 & .487\,$\pm$\,.013 \\
\textbf{\ours} & .377 & .383 & .401 & .363 & .381\,$\pm$\,.016 & .515 & .512 & .502 & .498 & .479 & .501\,$\pm$\,.014 \\
\bottomrule
\end{tabular}
\end{table*}

\paragraph{Encoding and retrieval.}
GNet learns visual features from the encoding task itself~\cite{styves2023gnet}. This distinction matters for comparison with ridge, which has access to pretrained image features that can support accurate voxel predictions even with a linear readout~\cite{conwell2024large}. We use the nine GNet networks per participant provided by the BERG recipe~\cite{gifford2025berg}. On \nsd, they were trained on the same 9{,}000 images per participant and cover seven visual-stream ROIs, two of which are split in half. BERG selected epochs using 485 of the 1{,}000 \nsd test images. We score the released networks on all 1{,}000 images over the voxels they cover (99.4--99.6\% of the \texttt{nsdgeneral} mask). On \laion, we train the networks from scratch on visual-stage voxel groups and select a checkpoint for each network separately.

The NeuroFlow row in \paperref{tab:main} uses NeuroFlow++~\cite{mai2026neuroflow}, which provides both encoding and retrieval predictions from one model per participant. We use the final weights on each dataset. For \laion, we obtain those weights with the released two-stage schedule, training the NeuroVAE for 30 epochs and the flow model for 50{,}000 updates.

MindEye2~\cite{scotti2024mindeye2} provides a further retrieval comparison. The released 40-session \nsd models were pretrained on seven other participants and fine-tuned on the target participant, with diffusion-prior and low-level objectives during training. We evaluate their retrieval pathway. For \laion, we train a retrieval model from scratch across all five participants, reducing its width from 4{,}096 to 1{,}024 and omitting both auxiliary objectives and participant-specific fine-tuning. We select its checkpoint by retrieval accuracy.

\paragraph{Caption generation.}
UMBRAE and MindLLM each train a brain encoder to condition a frozen language model. UMBRAE does so by predicting CLIP ViT-L patch features from fMRI and passing them to Shikra-7B~\cite{xia2024umbrae,chen2023shikra}. For each dataset, we train one brain encoder from random initialization across participants, sampling one trial per image per epoch and omitting image augmentation. We evaluate the final checkpoint with the released caption prompt. Shikra's instruction tuning included COCO-derived examples. Their overlap with the COCO images in our test sets (all \nsd images and 240 \laion images) is unknown.

In our MindLLM reimplementation~\cite{qiu2025mindllm}, we initialize the brain encoder with the released brain instruction tuning (BIT) weights. We fine-tune it across the participants in each dataset with Vicuna-7B v1.5 frozen and select the checkpoint by token cross-entropy. The initialization matters when interpreting the \nsd scores. BIT used recordings from \nsd participants 1--7 and captions for 998 of the 1{,}000 test images as targets for predicting the previous image. BIT used no \laion recordings, and its overlap with the captions for the 240 COCO-derived \laion test images is unknown.

\begin{table*}[tp]
\centering
\caption{\textbf{Encoding by region.}
For matched ridge, the encoding specialist, and \ours, we average voxelwise signed \rsq within each region, then across participants.
$\Delta$ gives the paired difference (\ours minus ridge) with a 95\% image-bootstrap interval.
Mid-ventral pools VO1, VO2, and LOC, and high ventral pools FFA, OFA, FBA, VWFA1, VWFA2, PPA, and, on \laion, ventral object-selective voxels.}
\label{tab:app_roi_encoding}
\footnotesize
\setlength{\tabcolsep}{4.5pt}
\begin{tabular}{@{}lcccc@{\hspace{14pt}}cccc@{}}
\toprule
& \multicolumn{4}{c}{\nsd} & \multicolumn{4}{c}{\laion} \\
\cmidrule(lr){2-5}\cmidrule(l){6-9}
Region & Ridge & Specialist & \textbf{\ours} & $\Delta$ & Ridge & Specialist & \textbf{\ours} & $\Delta$ \\
\midrule
All voxels & .159 & .167 & .174 & $+$.015\,{\scriptsize[$+$.012, $+$.018]} & .292 & .298 & .325 & $+$.033\,{\scriptsize[$+$.029, $+$.038]} \\
\addlinespace[2pt]
V1 & .205 & .219 & .256 & $+$.051\,{\scriptsize[$+$.047, $+$.055]} & .360 & .349 & .440 & $+$.081\,{\scriptsize[$+$.075, $+$.086]} \\
V2 & .171 & .189 & .216 & $+$.044\,{\scriptsize[$+$.041, $+$.048]} & .324 & .327 & .410 & $+$.087\,{\scriptsize[$+$.082, $+$.092]} \\
V3 & .163 & .176 & .198 & $+$.035\,{\scriptsize[$+$.031, $+$.039]} & .306 & .318 & .386 & $+$.080\,{\scriptsize[$+$.073, $+$.086]} \\
V4 & .164 & .178 & .191 & $+$.027\,{\scriptsize[$+$.023, $+$.032]} & .325 & .327 & .380 & $+$.055\,{\scriptsize[$+$.046, $+$.062]} \\
LOC & .151 & .156 & .161 & $+$.011\,{\scriptsize[$+$.005, $+$.016]} & .271 & .285 & .325 & $+$.054\,{\scriptsize[$+$.044, $+$.064]} \\
Mid-ventral & .161 & .165 & .170 & $+$.009\,{\scriptsize[$+$.004, $+$.014]} & .304 & .304 & .346 & $+$.042\,{\scriptsize[$+$.034, $+$.051]} \\
High ventral & .165 & .173 & .171 & $+$.006\,{\scriptsize[$+$.002, $+$.009]} & .358 & .373 & .378 & $+$.020\,{\scriptsize[$+$.014, $+$.025]} \\
FFA & .138 & .150 & .150 & $+$.012\,{\scriptsize[$+$.008, $+$.016]} & .366 & .397 & .397 & $+$.031\,{\scriptsize[$+$.024, $+$.039]} \\
PPA & .213 & .211 & .212 & $-$.001\,{\scriptsize[$-$.006, $+$.004]} & .391 & .384 & .381 & $-$.010\,{\scriptsize[$-$.017, $-$.002]} \\
\bottomrule
\end{tabular}
\end{table*}

\section{Per-participant results and budgets}
\label{app:per_subject}
With both the image and one source region, \ours predicted the remaining voxel responses more accurately than ridge for every participant in both datasets (\cref{tab:app_per_subject}).
With the source region alone, ridge led in all five \laion participants and \ours led in all four \nsd participants.
On \laion, adding the image raised mean signed $R^2$ by 0.159 for \ours and 0.027 for ridge, more than offsetting ridge's small lead with the source region alone (\paperref{tab:main}).

\paragraph{Training budgets.}
\label{app:budget}
On \laion, \ours used 441{,}000 updates and the five specialists together used 1{,}383{,}270 ($3.1\times$ as many). On \nsd the corresponding totals were 1{,}010{,}400 and 1{,}581{,}276 ($1.6\times$). Each update processed 64 single trials. We count complete training runs, including updates after the checkpoint used for scoring. For \ours, we report epoch 300 of 300 on \laion and epoch 590 of 600 on \nsd.

The joint model has a higher aggregate score than the specialist set on \laion and a similar score on \nsd (\cref{fig:efficiency}). The individual task scores appear in \paperref{tab:main}.

\begin{figure}[!htb]
\centering
\includegraphics[width=\columnwidth]{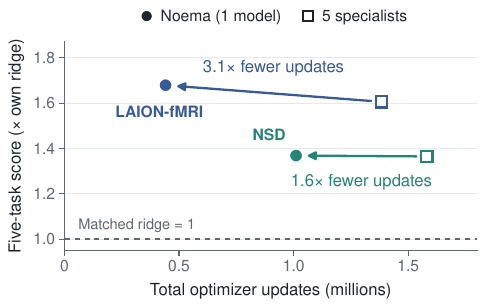}
\caption{\textbf{Five-task performance versus optimizer updates.}
Each arrow compares one joint run with the five specialist runs. Within each dataset, the vertical axis shows the geometric mean of the five model-to-ridge score ratios from \paperref{tab:main}.}
\label{fig:efficiency}
\end{figure}

\section{Encoding by region}
\label{app:roi_encoding}
An encoding score averaged over all modeled voxels leaves open where the joint model gains over ridge. To locate that difference, we take the predictions used in \paperref{tab:main} and score them within the same regions used by the fMRI tokenizer. Ridge, the encoding specialist, and \ours all receive the same final-layer DINOv3 features.

On both datasets the largest gains over ridge occur in early visual cortex, from V1 through V3 (\cref{tab:app_roi_encoding}). In V1 alone the difference in signed $R^2$ is 0.051 on \nsd and 0.081 on \laion. The advantage does not extend to every region. In the parahippocampal place area (PPA), \ours and ridge have nearly identical scores on \nsd, and ridge scores higher on \laion.

\section{Ablation protocols}
\label{app:ablations}

\subsection{Optimizer state and clipping on \laion}
\label{app:ablations_training}
Our training recipe gives each task its own AdamW moments and lowers the gradient clipping threshold. To distinguish their effects, we first compare shared and task-specific moments at the same clipping threshold of 1.0 (\paperref{tab:ablation_components}a). We then keep the task-specific moments and lower the threshold to 0.1. All three runs follow the same training schedule, and we evaluate them after 441{,}000 updates on the same five participants.

The run with the lower threshold supplies the \laion checkpoint in \paperref{tab:main}. Lowering the threshold improves encoding and image-conditioned completion. Retrieval rises from 95.9\% to 96.3\% and CIDEr from 10.2 to 10.6. Brain-only completion shows a small decrease in signed $R^2$, from 0.343 to 0.342.

\subsection{Optimizer state and clipping on \nsd}
\label{app:nsd_ablations}
We repeat the two comparisons on the four \nsd participants after 1{,}010{,}400 updates. Here the run with task-specific moments and a clipping threshold of 0.1 is the separately trained joint control in the last row of \paperref{tab:ablation_components}. As on \laion, lowering the threshold improves retrieval (98.1\% to 98.3\%) and captioning (CIDEr 58.8 to 58.9). Its effect on brain prediction differs across datasets. On \nsd, signed $R^2$ decreases by less than 0.002 on each of the three brain prediction tasks.

\subsection{Task removal, embeddings, and voxel mappings}
\label{app:ablations_arch}
For the task and architecture ablations, we train a separate joint control on each dataset, shown in the last row of \paperref{tab:task_ablation,tab:ablation_components}. We use the same image split and repeat averaging as in \paperref{tab:main}, and score every run at its final checkpoint.

Removing a task could benefit the others simply by freeing up training steps. To keep their exposure fixed, each run follows the control's sequence of tasks, trials, ROI masks, and mixing coefficients. When a removed task comes up, we skip its weight update and advance the learning-rate schedule. The retained tasks therefore see the same batches at the same points in training. Because the fMRI readout is shared, we can still score a completion task after removing its direct supervision (\paperref{tab:task_ablation}).

The architecture ablations keep all tasks and change how the model represents voxel identity. In \paperref{tab:ablation_components}b, we set one embedding (region, participant, or modality) to zero on both the input and target-query paths. Panel (c) tests how much the model gains from assigning each voxel its own read and write vectors. We share the read vectors, the write vectors, or both across tokens and participants. With a shared mapping, voxels in the same position within different tokens use the same vector, leaving one vector for each of the 80 positions.

\section{Image-conditioned perturbation queries}
\label{app:cofluct}
\subsection{Frozen virtual regional perturbations}
\label{sec:neuroscience-probes}

\paragraph{Data and models.}
We use all 1{,}121 main test images in five \laion participants (sub-01, 03, 05, 06 and 07) and all 1{,}000 shared test images in four \nsd participants (subj01, 02, 05 and 07), with no exclusions.
Each \laion participant has 240 images with four repetitions and 881 with eleven or twelve. Each \nsd test image has three repetitions.
The six regions are V1, V4, LOC, FFA, PPA and EBA. Panel (b) of \paperref{fig:noema-neuroscience} evaluates all 30 directed pairs, and panels (c,d) give the six source conditions equal weight.
Each model predicts its own starting source activity $S_0(x)$ from image $x$. \ours uses its image encoder and ridge uses an image-only ridge fit.
Both ridge stages use 512 training-set image principal components, in place of the full patch features used for the main tasks (\cref{app:ridge}). The region predictor also takes all source voxels as input.
We select ridge penalties by minimizing voxelwise response MSE on held-out training images, then refit on all training trials.
Responses use training-set voxel standardization. Both pipelines remain frozen and receive identical noise draws. Neither pipeline fits a target covariance or adds target residual noise.

\paragraph{Within-region coupling (b).}
For each image and seed, we draw 12 independent Gaussian source deviations $\epsilon_k$ and predict $\hat T_k=F_T(x,S_0(x)+\epsilon_k)$.
Noise is isotropic, with variance equal to the mean diagonal of the training source covariance $\Sigma_S$, estimated by averaging unbiased within-image covariances across training images with repeats, giving each image equal weight.
For both simulated and recorded trials, we subtract each image's trial mean, estimate covariance with denominator $n-1$ for $n$ trials, and average these matrices equally across images to obtain $C_{\rm pred}$ and $C_{\rm obs}$.
The error is $E=\|C_{\rm pred}-C_{\rm obs}\|_F/\|C_{\rm obs}\|_F$.
For each directed pair, we average errors over three seeds and then participants before computing $100(1-E_{\rm Noema}/E_{\rm ridge})$. The main text averages these percentages over the 30 pairs.
For a linear predictor, image and starting-activity terms vanish upon within-image centering.
In (a), the source highlight marks FFA in \laion S01. The predicted map contrasts two opposite displacements about the image-predicted source response, $F_T(x,S_0+\delta/2)-F_T(x,S_0-\delta/2)$, for one source noise vector drawn using training covariance. The recorded map contrasts the first two viewings of the same flamingo image (first minus second). Both show the five other regions in training-set voxel SD units on the same $\pm1.5$ scale. These illustrative contrasts are unpaired. The covariance in (b) uses the independent draws defined above.
Restricting \laion to its 881 high-repeat images or to three recorded trials per image in three fixed subsamples leaves the mean improvement near 6.0\%.

\paragraph{Between-region coupling (c,d).}
For each image and source region, we generate 256 independent trials at $S_0(x)+\epsilon_k$, with $\epsilon_k\sim\mathcal N(0,\Sigma_S)$. We reuse the same two banks of 128 draws across images and pair the draws across models.
In an eight-image pilot for one participant per dataset, the relative $\ell_2$ difference between the 256- and 512-draw vectors of 15 correlations was below 2\% for both models (relative to 512 draws).
Each trial combines the actual perturbed source with five predicted targets, using the mean of training-standardized voxels in each region.
We center trials separately within each image and source condition, compute unbiased covariances, average first over the six source conditions and then over images with equal weights, and normalize the pooled matrix to obtain noise correlations $R$.
The recorded reference similarly averages unbiased within-image covariances before normalization.
For each participant, $E_{\rm net}=\frac{1}{15}\sum_{r<s}(R^{\rm pred}_{rs}-R^{\rm obs}_{rs})^2$. Panel (c) shows $100(1-E_{\rm net,Noema}/E_{\rm net,ridge})$ and its participant mean.
A paired bootstrap over images (500 draws, synchronized across models and participants) gives 95\% intervals of [7.75,9.43]\% on \laion and [23.80,27.53]\% on \nsd, conditional on these participants, models and noise banks.
Using only three recorded \laion trials per image gives 8.45--9.00\% improvement across the three subsamples.
Panel (d) illustrates \laion participant S07 using all images and six source conditions.

\subsection{Content-directed regional queries}
\label{sec:content-directed-queries}

Regional interactions can carry information about particular visual features~\cite{celotto2023content,warrington2025communication}.
To ask how changes in represented content affect other regions, we shift the source response along a content axis learned from training data and measure the target's score along its corresponding axis.
The same frozen \ours supplies both the starting source response from the image and the target predictions after perturbation.

\begin{figure*}[t]
\centering
\includegraphics[width=\textwidth]{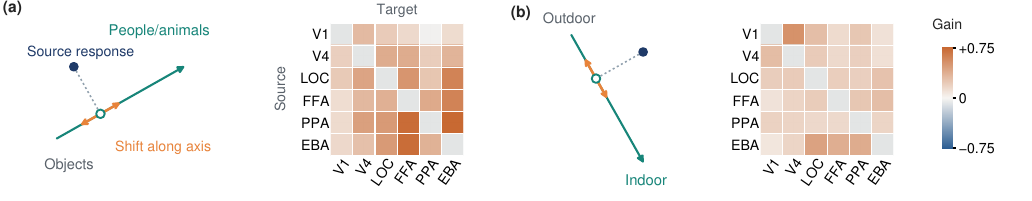}
\caption{\textbf{Content-directed regional queries.}
The diagrams illustrate how a projection onto a training-defined content axis gives a content score.
Keeping each image fixed, we shift the source score in opposite directions and measure the change in the target's score along its corresponding axis.
Matrices show the predicted gain in target SDs per source SD for (a) people/animals versus objects and (b) indoor versus outdoor.
Rows are sources and columns are targets, covering all 30 directed pairs.
Gains are averaged over 1{,}121 test images and five \laion participants. Gray diagonal cells are not queried.}
\label{fig:noema-content-queries}
\end{figure*}

\paragraph{Regional sensitivity to content.}
\Cref{fig:noema-content-queries} shows two contrasts across all 30 directed pairs.
For PPA as source and EBA as target, the predicted gain is 0.74 for people/animals versus objects and 0.16 for indoor versus outdoor, averaged over 1{,}121 images and five \laion participants.
The different gains describe how the model's regional sensitivity depends on which content feature we perturb.

\paragraph{Content axes.}
For each region and content contrast, we define a unit-length axis $w_{r,k}$ from the difference between mean responses to two groups of training images defined by their captions.
Responses use training-set voxel standardization, followed by removal of each response's regional spatial mean.
Trials are weighted inversely by their image's repeat count, giving each training image equal weight.
The displayed contrasts compare captions mentioning people or animals with those mentioning objects but neither people nor animals, and indoor-only with outdoor-only captions.
Both axes point toward the first group.

\paragraph{Regional queries.}
Let $S_0(x)$ be \ours's image-only prediction for source region $s$, and let $F_t$ denote its frozen image-and-source predictor for target region $t$.
For each axis, $\sigma_{r,k}=\sqrt{w_{r,k}^{\top}\Sigma_r w_{r,k}}$ is the content-score SD under the training within-image covariance $\Sigma_r$ defined in \cref{sec:neuroscience-probes}.
Holding the image fixed, we query the model at two source states to obtain the target predictions
\begin{equation}
\widehat T^{\pm}=F_t\!\left(x,S_0(x)\pm\sigma_{s,k}w_{s,k}\right).
\end{equation}
The displayed gain is
\begin{equation}
G_{s\rightarrow t}^{(k)}(x)=
\frac{w_{t,k}^{\top}(\widehat T^{+}-\widehat T^{-})}{2\sigma_{t,k}}.
\end{equation}
It measures change in the target content score, in target SDs, per source content-score SD.
Positive and negative gains indicate aligned and opposing score changes, respectively.

\paragraph{Image and participant averages.}
\Cref{fig:noema-content-queries} averages $G_{s\rightarrow t}^{(k)}(x)$ over all 1{,}121 test images within each of the five \laion participants, then gives each participant equal weight.
Each query retains its own image context and image-predicted starting activity. We average the resulting gains.
The figure includes all 30 directed pairs and both previously selected contrasts, without selecting images or edges.
The contrasts were originally chosen after viewing six candidate maps to illustrate different response profiles.
The full-image analysis uses the same frozen, participant-specific training axes and model weights.
The projection diagrams are schematic.
The matrices summarize the model's response gains. The noise correlations in \paperref{fig:noema-neuroscience}d quantify shared trial-to-trial variability.

\begin{table*}[t]
\centering
\caption{\textbf{Novel stimulus types on \laion.}
We evaluate \ours, the specialists, and ridge with the checkpoints and penalties of \paperref{tab:main} on 371 out-of-distribution (OOD) images (top) and, for reference, on the 240 standard test images with four repeats (bottom).
We fixed all models before scoring the OOD images (\cref{app:ood}). In both blocks, we average repeated responses to each image before inference.
Metrics follow \paperref{tab:main}, with retrieval candidates and CIDEr document frequencies determined separately for each block. Retrieval uses 300 candidates in the top block and all 240 images in the bottom block ($^\dagger$).
Subscripts give the standard deviation across the five participants. Bold marks the best mean in each column within a block.}
\label{tab:ood}
\small
\setlength{\tabcolsep}{4pt}
\resizebox{\ifdim\width>\textwidth\textwidth\else\width\fi}{!}{%
\begin{tabular}{@{}lccccc@{}}
\toprule
 & Enc & \multicolumn{2}{c}{Decoding} & \xreg & \xregimg \\
\cmidrule(lr){3-4}
Method & $R^2\uparrow$ & \makecell{Image\\ret.$\uparrow$} & CIDEr$\uparrow$ & $R^2\uparrow$ & $R^2\uparrow$ \\
\midrule
\multicolumn{6}{@{}l}{\emph{Out-of-distribution images (371)}} \\
Ridge (matched) & .222\sdv{.028} & 16.8\sdv{3.1} & 3.46\sdv{0.49} & \textbf{.332}\sdv{.011} & .325\sdv{.031} \\
\ours (single-task) & .231\sdv{.025} & 83.2\sdv{11.9} & 6.65\sdv{1.17} & .326\sdv{.012} & .420\sdv{.028} \\
\textbf{\ours} & \textbf{.240}\sdv{.041} & \textbf{85.2}\sdv{9.9} & \textbf{9.15}\sdv{0.83} & .321\sdv{.012} & \textbf{.432}\sdv{.032} \\
\midrule
\multicolumn{6}{@{}l}{\emph{Test images with four repeats (240; reference)}} \\
Ridge (matched) & .203\sdv{.018} & 21.8$^\dagger$\sdv{4.5} & 3.79\sdv{0.49} & \textbf{.315}\sdv{.006} & .306\sdv{.018} \\
\ours (single-task) & .206\sdv{.022} & 90.5$^\dagger$\sdv{12.5} & 8.53\sdv{0.95} & .309\sdv{.006} & .407\sdv{.015} \\
\textbf{\ours} & \textbf{.222}\sdv{.037} & \textbf{91.3$^\dagger$}\sdv{11.4} & \textbf{10.17}\sdv{0.70} & .304\sdv{.007} & \textbf{.418}\sdv{.017} \\
\bottomrule
\end{tabular}}
\end{table*}

\section{Out-of-distribution evaluation}
\label{app:ood}

\paragraph{Images and protocol.}
The official \laion out-of-distribution (OOD) set~\cite{laionfmri2026} contains 371 images, disjoint from every participant's training images and the standard test set.
It comprises 113 synthetic stimuli, including shapes, silhouettes, Gabor patches, and illusions, and 258 photographs with unusual scenes, object relations, and other visual variations.
Each participant saw each image four times, except for one image with three available trials in sub-03. We average the available responses before inference.
The repeat-matched reference uses the 240 standard test images with four repeats.

\paragraph{Frozen models.}
We evaluate the main \laion model, specialists, and ridge baselines using checkpoints and penalties fixed before OOD scoring, without fitting or selection on these images.
The OOD recordings contributed to label-free preprocessing, including session normalization and voxel selection. \Cref{tab:ood} reports all five tasks using the same scoring procedures as \paperref{tab:main}.

\paragraph{Conditional queries by stimulus type.}
In the post hoc analysis in \paperref{fig:ood_categories}, we use measured V1 as the source and all remaining modeled visual voxels as targets, with identical source and target masks for V1-only and V1+image queries.
With both inputs, \ours scores 0.422 across all 371 images in panel (b). Averaging the same task over all source ROIs gives 0.432 in \cref{tab:ood}.
Each model's image-only encoding query predicts all voxels. Scoring those predictions on the same non-V1 target voxels gives slightly lower values than the all-voxel encoding scores in \cref{tab:ood}.
All \ours scores use the main checkpoint, whereas the controls use the corresponding task-specific specialists or fitted ridge maps.

For each official stimulus type, named as in the dataset release, we compute signed $R^2$ across its images for each target voxel, average over target voxels, and then weight participants equally.
The plotted gain is V1+image minus V1-only, with descriptive 95\% percentile intervals from 2{,}000 paired image-bootstrap draws that resample the same image IDs across both conditions and all participants.
The intervals are unadjusted and conditional on the fitted models and observed participants.
Each thumbnail is the first image of its category by official ID.

We compute the pooled scores from correlations across all OOD images, so averaging the category scores need not recover the pooled values.
Panel (a) shows \ours, and panel (b) compares it with both controls.
The Gabor and natural-illusion categories contain ten and eight images.

\section{Construction of the example figures}
\label{app:figures}
\paragraph{Response maps in \paperref{fig:qualitative}(a,b).}
Panel (a) compares encoding at two scales. The $\Delta R^2$ map shows where \ours scores above or below ridge in signed $R^2$ across test images. The neighboring maps show responses to a single image. Here Pearson's $r$ measures how closely the predicted pattern matches the recording across voxels.

For encoding, we rank test images by the pattern correlation of \ours across all modeled voxels. For completion, we predict activity outside V1 from measured V1 alone and from V1 with the image. Panel (b) shows the lateral occipital complex (LOC), so we rank images by the increase in signed pattern $r^2$ within LOC when we add the image. For each task and dataset, we choose the eligible image nearest the 90th percentile over all test images. Eligible images depict no people and come from THINGSplus on \laion and COCO on \nsd.

\paragraph{Decoding examples in \paperref{fig:qualitative}(c).}
The 300-way retrieval benchmark includes the image the participant saw (\cref{app:evaluation}). In panel (c), we leave that image out to see which other images the model retrieves from the participant's response. For \laion we search 12{,}904 training images pooled across participants. For \nsd we use 4{,}863 photographs outside the four participants' training and test sets. We screen both galleries for people and near-duplicates of test images, then rank candidates by cosine similarity to the predicted DINOv3 features.

To find examples where the two decoding tasks agreed, we looked for cases where the caption named the main object and all three nearest neighbors depicted it. Six of 364 eligible \laion images and four of 80 eligible \nsd images met this criterion. We chose two cases per dataset. Each appears with the caption generated by \ours, the caption retrieved by ridge, and the shortest human reference.

\paragraph{Image choice and repeat comparisons in \paperref{fig:teaser}.}
The teaser follows one of the four qualifying \nsd images through both decoding and brain prediction. To choose among them, we ranked each image against the test set on whole-mask encoding, LOC completion from V1, and LOC completion from V1 and the image. We chose the image with the highest minimum percentile. It ranked at the 51st, 76th, and 59th percentiles, respectively.

Panel (c) asks how much the V1 measurement tells us about a particular viewing. For each of the 1{,}000 test images in \nsd subj01, we use all three recordings. The image-only prediction stays fixed. To predict activity outside V1, we pair the image with V1 from either the same viewing as the target or a different viewing. Each bar averages pattern correlations first within images and then across images. With V1 alone from the same viewing, mean $r$ is $0.49$ for ridge and $0.51$ for \ours.

\onecolumn
\section{Code and data sources}
\label{app:sources}
We use the released fMRI derivatives under each dataset's terms of use. \Cref{tab:app_sources} lists the releases used for the voxel responses and stimulus images, along with the pretrained feature models, baseline implementations, and caption scorers used in the comparisons above.
\begin{table}[!ht]
\centering
\footnotesize
\setlength{\tabcolsep}{4pt}
\urlstyle{same}
\caption{\textbf{Public datasets, pretrained models, and software used in the experiments.}}
\label{tab:app_sources}
\begin{tabular}{@{}p{0.42\textwidth}p{0.55\textwidth}@{}}
\toprule
Resource & Source \\
\midrule
\multicolumn{2}{@{}l}{\textit{Datasets}} \\
\laion~\cite{laionfmri2026} & \url{https://laion-fmri.hebartlab.com/} \\
Natural Scenes Dataset~\cite{allen2022massive} & \url{https://naturalscenesdataset.org/} \\
MindEye2 release of \nsd, with checkpoints~\cite{scotti2024mindeye2} & \url{https://huggingface.co/datasets/pscotti/mindeyev2} \\
COCO images and captions~\cite{lin2014microsoft} & \url{https://cocodataset.org/} \\
\midrule
\multicolumn{2}{@{}l}{\textit{Frozen feature and text models}} \\
DINOv3 ViT-Small, LVD-1689M weights~\cite{simeoni2025dinov3} & \url{https://huggingface.co/facebook/dinov3-vits16-pretrain-lvd1689m} \\
all-mpnet-base-v2 sentence encoder and tokenizer & \url{https://huggingface.co/sentence-transformers/all-mpnet-base-v2} \\
\midrule
\multicolumn{2}{@{}l}{\textit{External methods}} \\
BERG, with GNet weights and training code~\cite{styves2023gnet,gifford2025berg} & \url{https://github.com/gifale95/BERG} \\
NeuroFlow code and weights~\cite{mai2026neuroflow} & \url{https://github.com/MichaelMaiii/NeuroFlow} \\
MindEye2 code~\cite{scotti2024mindeye2} & \url{https://github.com/MedARC-AI/MindEyeV2} \\
UMBRAE code and its Shikra-7B weights~\cite{xia2024umbrae,chen2023shikra} & \url{https://github.com/weihaox/UMBRAE} \\
MindLLM code and brain-instruction-tuned weights~\cite{qiu2025mindllm} & \url{https://github.com/Graph-and-Geometric-Learning/MindLLM} \\
\midrule
\multicolumn{2}{@{}l}{\textit{Evaluation}} \\
COCO caption evaluation, \texttt{pycocoevalcap} 1.2~\cite{vedantam2015cider} & \url{https://github.com/salaniz/pycocoevalcap} \\
BrainHub, 982-image \nsd caption subset~\cite{xia2024umbrae} & \url{https://github.com/weihaox/BrainHub} \\
\bottomrule
\end{tabular}
\end{table}

\clearpage
\onecolumn
\section{Additional qualitative examples}
\label{app:qualitative-more}
For individual test images, we show where \ours predicts activity and what it retrieves or describes from the measured response. We average each image's repeated fMRI measurements before inference.

\begin{figure}[!ht]
\centering
\includegraphics[width=\textwidth,height=6.35in,keepaspectratio]{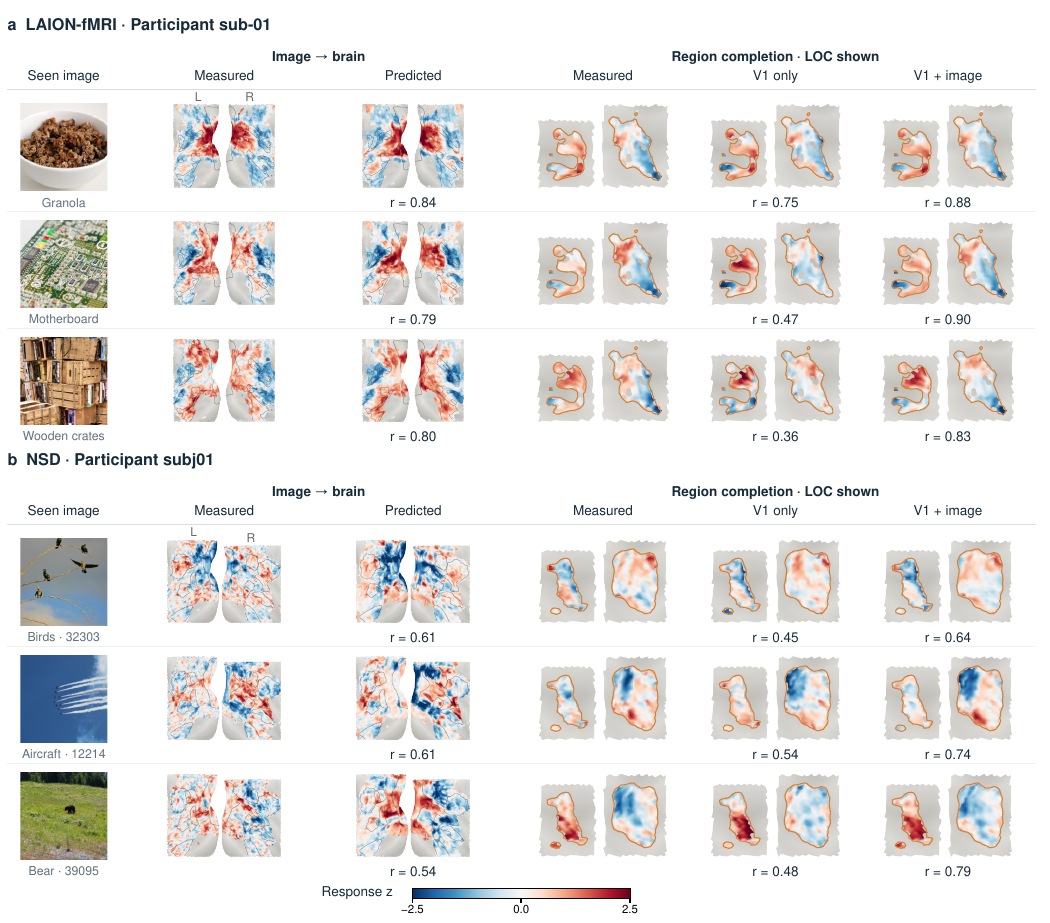}
\caption{\textbf{Encoding and completion for additional test images.}
For \laion sub-01 and \nsd subj01, the left columns pair each measured response with the pattern predicted from the image. The right columns focus on LOC (orange outline) and show how its predicted response changes when the model receives the image along with measured V1.
We standardize each encoding map across all modeled voxels and each completion map across LOC voxels. The printed $r$ is the Pearson correlation between the predicted and measured patterns across those voxels.
We chose visually distinct images with high correlations on both tasks and higher LOC correlations when the image was available.}
\label{fig:app-qual-brain}
\end{figure}

\clearpage
\begin{figure}[!ht]
\centering
\includegraphics[width=\textwidth,height=7.55in,keepaspectratio]{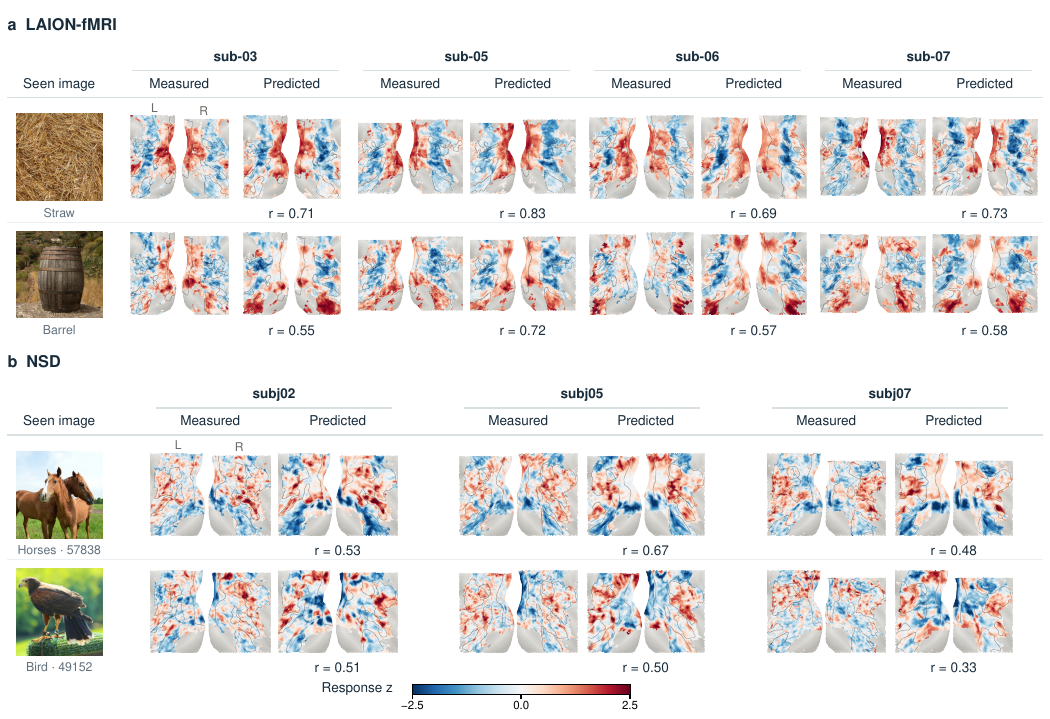}
\caption{\textbf{Encoding the same images across participants.}
Each row shows responses to one image shared by the participants of that dataset. Each pair of maps compares the measured and predicted activity for one participant. Contours mark V1, V4, LOC, FFA, PPA, and EBA. Map scaling and pattern correlations follow \cref{fig:app-qual-brain}.
To choose the rows, we averaged each test image's pattern correlation over the participants shown. Among eligible images that had not appeared in earlier figures, we chose the one closest to the 90th percentile of these averages for the upper row and the one closest to the median for the lower row.}
\label{fig:app-qual-brain-subjects}
\end{figure}

\clearpage
\begin{figure}[!ht]
\centering
\includegraphics[width=\textwidth,height=7.75in,keepaspectratio]{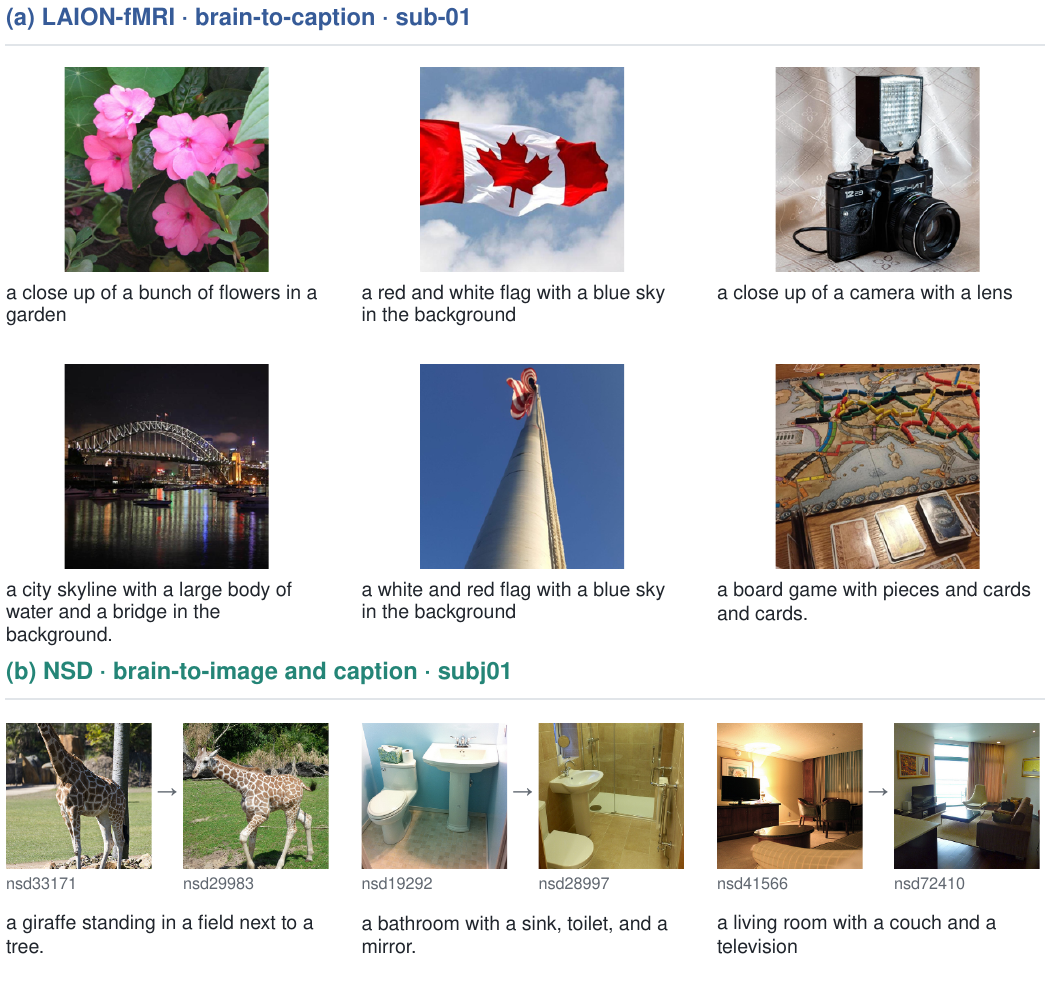}
\caption{\textbf{Additional decoding examples for \laion sub-01 and \nsd subj01.}
(a) The caption beneath each \laion image was generated from the participant's fMRI response. (b) For \nsd, the caption and the retrieved photograph both come from the response to the image on the left. The photograph on the right is the nearest match to the predicted features in the gallery of \paperref{fig:qualitative}(c).
We selected examples for agreement with the visible content and for variety across scenes. The captions reproduce the model's wording.}
\label{fig:app-qual-decoding-first}
\end{figure}

\clearpage
\begin{figure}[!ht]
\centering
\includegraphics[width=\textwidth,height=7.55in,keepaspectratio]{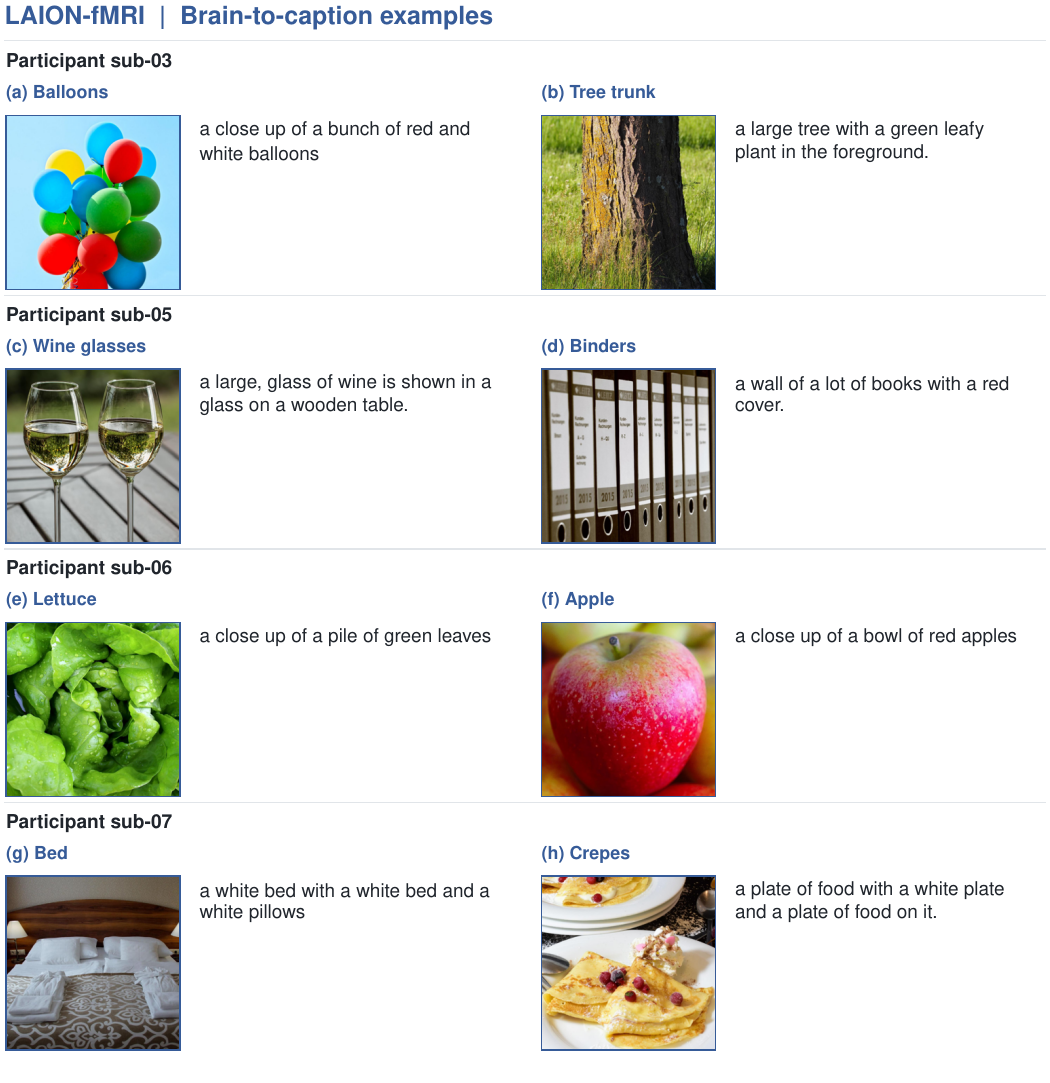}
\caption{\textbf{Captions generated from \laion responses.}
Each row shows two THINGSplus images viewed by one participant. Starting with the highest per-image CIDEr scores, we read the candidate captions and chose examples that described visible content and covered different objects across participants.
The captions retain the model's wording. In (f), for example, the model identifies the apple and adds a bowl that is absent from the image.}
\label{fig:app-qual-laion-subjects}
\end{figure}

\clearpage
\begin{figure}[!ht]
\centering
\includegraphics[width=\textwidth,height=7.55in,keepaspectratio]{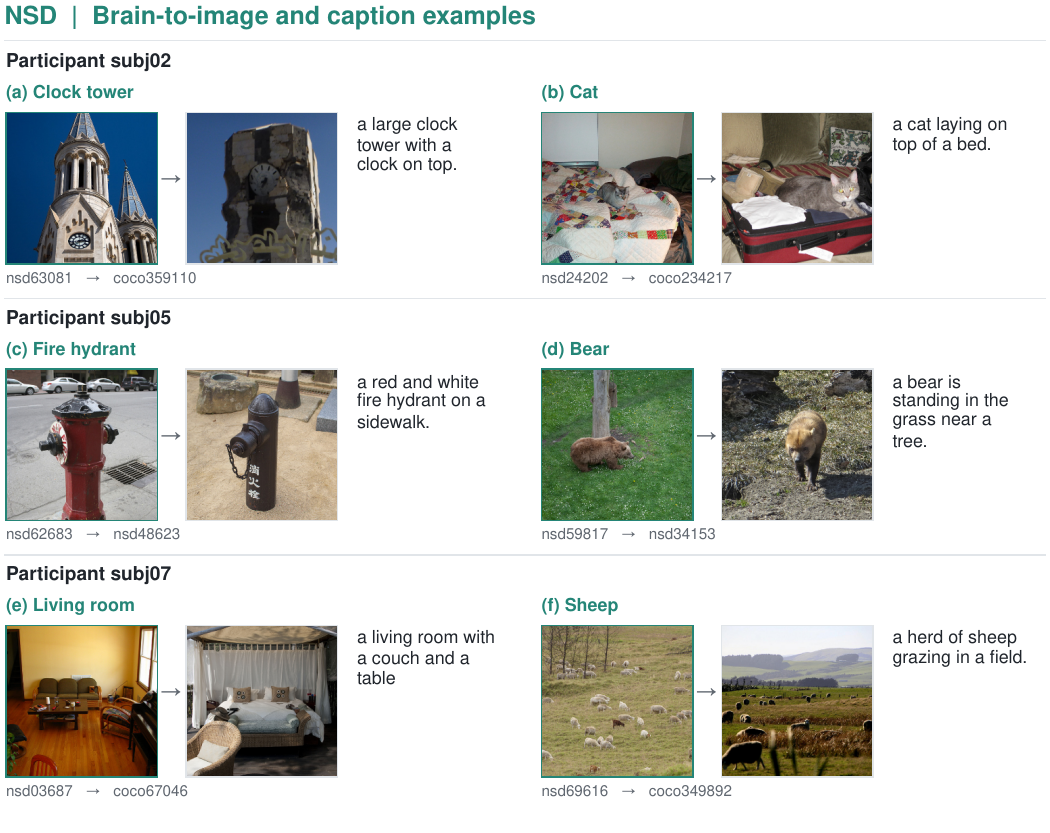}
\caption{\textbf{Retrieval and captioning from \nsd responses.}
The left image in each pair is the stimulus. The right image is the closest match to the predicted features in the gallery of \paperref{fig:qualitative}(c). A \texttt{coco} prefix identifies gallery photographs outside \nsd. The caption beside each pair was generated from the response to the stimulus.
For each participant, we read the captions in descending order of per-image CIDEr and selected the first two cases where the caption described the scene and the retrieved photograph depicted no people. We excluded stimuli already shown for another participant.}
\label{fig:app-qual-nsd-subjects}
\end{figure}

\clearpage
\begin{figure}[!ht]
\centering
\includegraphics[width=\textwidth,height=7.30in,keepaspectratio]{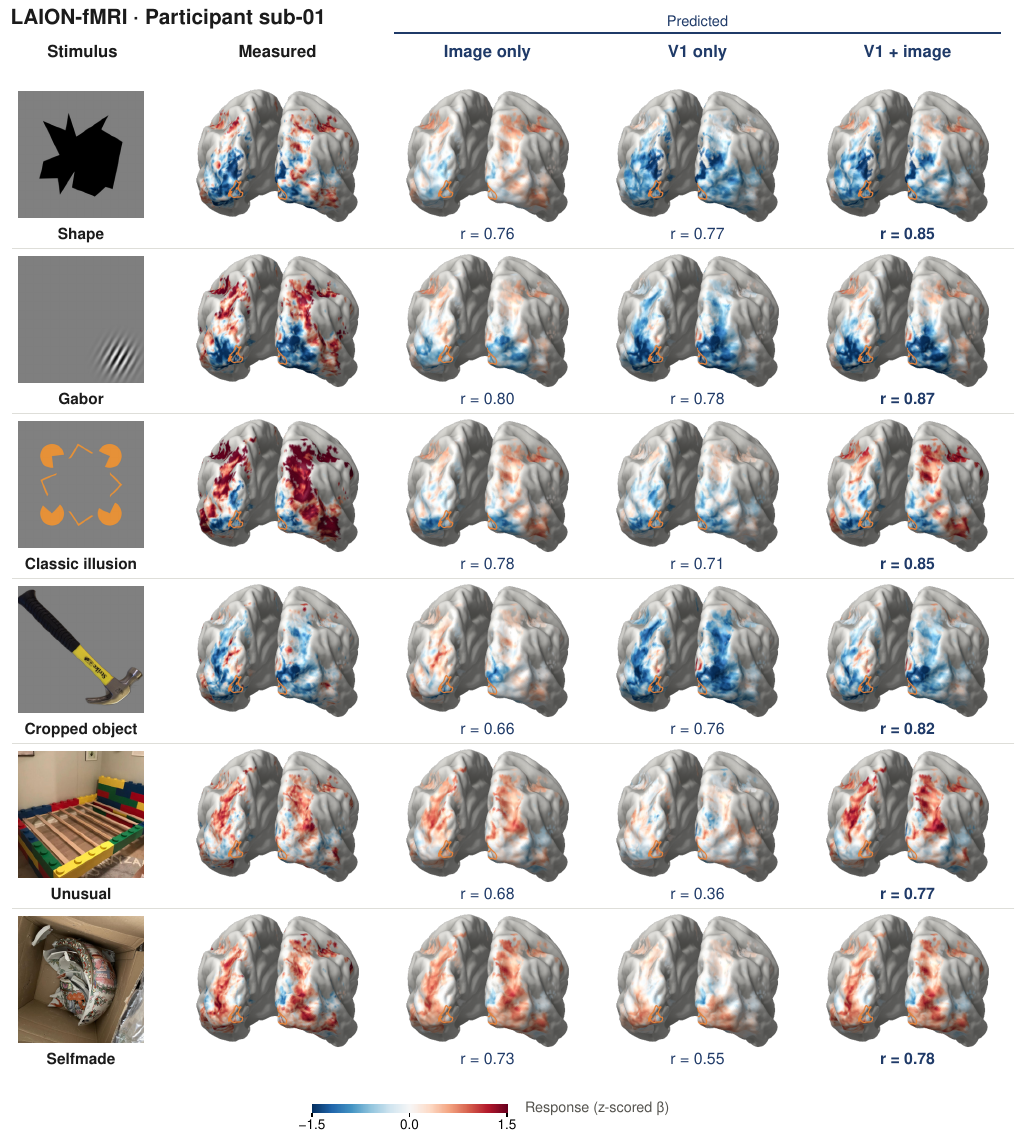}
\caption{\textbf{Conditional predictions for additional out-of-distribution stimuli.}
Each row compares the measured response outside V1 in \laion sub-01 with the patterns predicted from the image alone, measured V1 alone, and both together. Measured responses, including the V1 input, are averaged over four viewings. All maps share a response scale. The orange outline marks V1, and $r$ is the Pearson pattern correlation across the 14,692 target voxels for the image shown. The classic-illusion stimulus is a Kanizsa control.
We chose six categories after inspecting the scores. Within each, we kept images for which the combined correlation exceeded both single-input correlations by at least 0.05 and show the one with the highest combined correlation. \Cref{tab:ood} gives the results for all 371 stimuli.}
\label{fig:app-qual-ood}
\end{figure}

\clearpage
\twocolumn
{\small
\putbib[references]
}

\endgroup
\end{document}